\documentclass[preprint,3p,11pt,number]{elsarticle}

\usepackage{amsmath,amssymb,amsthm}
\usepackage{graphicx}
\usepackage{booktabs}
\usepackage{tabularx}
\usepackage{xcolor}
\usepackage[colorlinks=true,linkcolor=blue!60!black,citecolor=blue!60!black,urlcolor=blue!60!black]{hyperref}

\journal{Wave Motion}
\newcommand{\bm}[1]{\mathbf{#1}}
\newcommand{\grad}{\nabla}
\newcommand{\curl}{\nabla\times}
\newcommand{\dd}{\mathrm{d}}
\newcommand{\lag}{\langle}
\newcommand{\rag}{\rangle}

\begin{document}

\begin{frontmatter}

\title{Propagation of Rayleigh and Love Waves on Curved Surfaces of Homogeneous and Layered Media}

\author[wpu]{Xiaohuan Jiang}
\author[cug]{Shaoqian Hu\corref{cor1}}
\ead{hushaoqian@cug.edu.cn}
\cortext[cor1]{Corresponding author.}

\affiliation[wpu]{organization={School of Civil Engineering and Architecture, Wuhan Polytechnic University},
            city={Wuhan},
            postcode={430023},
            country={China}}

\affiliation[cug]{organization={Hubei Subsurface Multi-Scale Imaging Key Laboratory, School of Geophysics and Geomatics, China University of Geosciences},
            city={Wuhan},
            postcode={430074},
            country={China}}

\begin{abstract}
Boundary curvature modifies the local phase velocity of elastic surface waves
across ultrasonic nondestructive evaluation, curved surface-acoustic-wave
waveguides, and topographic seismic imaging, yet published homogeneous
Rayleigh-wave approximations yield conflicting sensitivities and their
extension to stratified media requires care. We establish a unified
first-principles perturbation framework for the first-order local modal
curvature dispersion of isolated Rayleigh and Love branches in isotropic
homogeneous and locally conformally stratified media. Exact spherical and
cylindrical secular benchmarks reconcile published homogeneous Rayleigh-wave
coefficients ($a_\alpha = +1.9139$, $a_\beta = -0.1343$ at $\nu=0.25$) and
pinpoint the algebraic and typographical origins of discrepancies in four
widely cited formulations, explaining up to $8.5\times$ transverse errors and
convex-sphere sign reversals. For vertically heterogeneous Rayleigh waves, a
stationary Hamilton--Rayleigh variational principle yields
material-derivative-free curvature integrals evaluated on flat-reference
eigenfunctions; on a two-layer crustal model, Airy-phase dispersion reduces
along-track sensitivity by $75\%$ and amplifies transverse sensitivity by
$2.8\times$, independently confirmed against exact two-layer spherical
spheroidal modes (for $a_\alpha+a_\beta$) and circumferential and axial
cylindrical modes (for $a_\alpha$ and $a_\beta$ separately). For layered Love
waves, retaining the curvilinear elastic shear-traction condition amplifies
transverse sensitivity by a factor of $3$ over scalar Neumann approximations,
confirmed by toroidal and torsional benchmarks. Finally, we recast the
directional shift into a dispersive tangent-plane $2\psi$ apparent azimuthal
anisotropy law and delineate the separate weak-curvature, slow-variation, and
modal-isolation assumptions governing curved-surface propagation.
\end{abstract}


\end{frontmatter}

\section{Introduction}
\label{sec:intro}

Surface elastic waves guided along smooth curved traction-free boundaries arise
across a broad spectrum of elastodynamics and applied wave physics---including
ultrasonic nondestructive testing (NDT) of pipes, cylindrical shells, and
aerospace components, curved surface-acoustic-wave (SAW) waveguides, borehole
acoustics, and seismic surface-wave propagation and ambient-noise surface-wave tomography across
Earth's undulating topography \citep{Hu2020JGR_EHS,Hu2025EPSL}. In the
high-frequency locally frozen weak-curvature regime ($k_0\rho \gg 1$, where
$k_0=\omega/c_0$ is the flat-surface wavenumber and $\rho$ is the local radius
of curvature, together with tangential slow variation and modal isolation
discussed in Section~\ref{sec:limitations}), boundary curvature induces a
first-order local modal dispersion whose relative phase-velocity perturbation
takes the linear form
\begin{equation}\label{eq:universal}
\frac{\delta c}{c_0} = -\frac{\delta k}{k_0}
= \frac{a_\alpha\,g + a_\beta\,p}{k_0}
= -\frac{D_1\,g + D_2\,p}{k_0},
\end{equation}
where $g = 1/\rho_\alpha$ and $p = 1/\rho_\beta$ denote the normal curvatures
along and transverse to the propagation direction (positive for a convex
surface whose centers of curvature lie inside the elastic solid), and
$a_\alpha=-D_1$, $a_\beta=-D_2$ are dimensionless curvature sensitivity
coefficients. Because $g$ and $p$ depend on propagation azimuth $\theta$ on any
non-spherical surface, \eqref{eq:universal} simultaneously shifts the local
isotropic phase velocity and generates a frequency-dependent $2\psi$ apparent
azimuthal anisotropy.

Despite more than six decades of theoretical analysis, two fundamental
obstacles have prevented the routine, reliable use of \eqref{eq:universal} in
both engineering elastodynamics and geophysical imaging. The first obstacle is
a persistent, unresolved contradiction among published homogeneous
Rayleigh-wave asymptotic formulas. Exact secular equations on spheres
\citep{Love1911,Ewing1957,Pekeris1958,Dahlen1998} and circular cylinders
\citep{Viktorov1967,Achenbach1999} established early ground truth for
constant-curvature geometries, while the classical asymptotic analyses of
\citet{Babich1962} and \citet{Gregory1971} derived exact first-order
coefficients for arbitrary smooth 3-D curved surfaces (complemented by the
complex-ray formulation of \citet{Keller1964} and the exact cylindrical and
spherical asymptotic comparisons of \citet{Kirpichnikova2010}). Yet four widely cited
subsequent WKB, parabolic-equation, and boundary-layer treatments---including
two influential \emph{Wave Motion} studies by \citet{Babich2004} and \citet{Zhang2020} as
well as \citet{Biryukov1995} and \citet{Jin2005} (whose overlap with earlier
results was noted by \citet{Krylov2010}), several of which continue to
underpin recent curved-interface extensions \citep[e.g.,][]{Li2021}---agree
on the qualitative $O((k_0\rho)^{-1})$ scaling and positive along-track shift
($a_\alpha > 0$), yet diverge sharply in magnitude---and even in sign for
transverse or spherical curvature. At Poisson's ratio $\nu=0.25$, their
transverse coefficients $a_\beta$ differ by up to a factor of $8.5$, two
treatments flip the sign of $a_\beta$ or $a_\alpha+a_\beta$, and one printed
formula predicts that Rayleigh waves slow down rather than speed up on a convex
sphere. Because later studies have generally evaluated these formulas without
re-deriving them from first principles against all three canonical asymptotic
limits, the exact algebraic or typographical origin of each quantitative
discrepancy has remained systematically unresolved.

The second obstacle concerns vertical material heterogeneity and the link
between curved-boundary asymptotics, stratified elastodynamics, and modern
topographic imaging. In vertically stratified media, surface-wave propagation
is classically formulated via JWKB and variational principles
\citep{Takeuchi1972,Woodhouse1974,KeilisBorok1989,Tromp1992,Tromp1993,Dahlen1998}, and more
recently via rigorous semiclassical pseudodifferential calculus for stratified
elastic half-spaces with smooth boundary topography
\citep{deHoop2020a,deHoop2020b,deHoop2021,deHoop2023}. In that space-adiabatic
semiclassical framework, the leading-order (principal symbol) effective
Hamiltonian governs surface-wave bicharacteristics on the curved 2-D boundary
using the local flat-stratified eigenvalue problem---providing the mathematical
basis for recent topography-incorporated seismic tomography schemes such as
triangulated-mesh shortest-path ray tracing \citep{Du2024} and curved-surface
adjoint-state eikonal tomography for isotropic \citep{Hao2024,Xu2025} and
azimuthally anisotropic media \citep{Hao2026}. However, these zeroth-order
tangent-plane eikonal frameworks capture only geodesic path lengthening and ray
bending while retaining the flat-surface local phase velocity $c_0(\omega)$,
thereby omitting the subprincipal ($O((k_0\rho)^{-1})$) curvature-induced
dispersion and apparent $2\psi$ anisotropy in \eqref{eq:universal}. Meanwhile,
the abstract pseudodifferential theory establishes the leading local spectral
operator and symmetry-dependent separation but does not furnish explicit,
computationally ready formulas for the dispersive curvature coefficients
$a_\alpha(\omega)$ and $a_\beta(\omega)$ of arbitrary layered media.
Consequently, it has remained unclear how strongly vertical stratification
modifies curved-surface sensitivities relative to homogeneous proxies, and
while WKB treatments of curved Love-type layers have been explored
\citep[e.g.,][]{Patnaik2020}, an elastodynamic curvature perturbation theory
for layered SH Love waves incorporating exact curvilinear shear traction and
benchmarked against curved-geometry analytical solutions has been lacking.

The objective of this paper is to resolve both obstacles by establishing a
unified, analytically benchmarked first-order curvature perturbation framework
that connects classical curved-surface elastodynamics
\citep{Babich1962,Gregory1971,Babich2004,Zhang2020} with stratified
variational and semiclassical surface-wave theory
\citep{Woodhouse1974,KeilisBorok1989,Tromp1992,deHoop2020a,deHoop2020b,deHoop2021} and modern
topographic imaging \citep{Du2024,Hao2024,Hao2026}. The remainder of the paper
is organized as follows. In Section~\ref{sec:rayleigh-hom}, we re-derive the
curvilinear kinematics, depth equation, and boundary conditions for homogeneous
Rayleigh waves from first principles. Section~\ref{sec:audit} validates
the resulting sensitivities against an exact three-geometry analytical
benchmark triad (homogeneous sphere spheroidal modes, circumferential cylinder,
and axial Pochhammer--Chree cylinder), pinpoints the exact algebraic and
typographical error mechanisms in \citet{Biryukov1995}, \citet{Babich2004},
\citet{Jin2005}, and \citet{Zhang2020}, and recasts \eqref{eq:universal} into
an explicit local $2\psi$ apparent azimuthal anisotropy law via Euler's
curvature theorem. Section~\ref{sec:layered-rayleigh} extends the theory to
arbitrary vertically heterogeneous (layered) Rayleigh waves via a
material-derivative-free Hamilton--Rayleigh variational integral and quantifies
the pronounced Airy-phase departure from homogeneous predictions on a two-layer
crustal model (validated independently against exact concentric two-layer sphere
spheroidal modes and exact two-layer circumferential and axial cylindrical
modes). Section~\ref{sec:love} develops the corresponding elastodynamic
perturbation theory for layered SH-polarized Love waves, validates it against
exact concentric layered-sphere toroidal oscillations ($T_l$) and axial
torsional cylinder modes---revealing a factor-of-$3$ transverse shear-traction
correction missed by scalar Neumann approximations---and diagnoses the failure
of naive phase-integral WKB via exact Airy functions. Finally,
Section~\ref{sec:seismo} presents illustrative correction-magnitude contours,
path-versus-phase-delay scaling, and the separate asymptotic validity
assumptions (including the distinction between local modal eigenvalues and
finite-frequency displacement measurements), while
Section~\ref{sec:conclusions} summarizes the main conclusions. Full-wave 3-D
numerical verification and seismic tomographic applications are deferred to a
companion geophysical study.

\section{Curvilinear Perturbation for Homogeneous Rayleigh Waves}
\label{sec:rayleigh-hom}

\paragraph{Notation convention.}
To maintain continuity with both elastodynamic and seismological conventions,
bulk wave speeds are denoted $(c_L, c_S)$ in Section~\ref{sec:rayleigh-hom},
$(v_p, v_s)$ in Sections~\ref{sec:audit}--\ref{sec:layered-rayleigh}, and
$(\beta_1, \beta_2)$ for layered SH speeds in Section~\ref{sec:love}.
Throughout the manuscript, $h$ denotes flat layer thickness, $H=(\kappa_1+\kappa_2)/2$
denotes mean surface curvature, and $h_{\mathrm{top}}$ denotes topographic
elevation amplitude; similarly, $A_{2\psi}$ denotes the $2\psi$ apparent
azimuthal anisotropy amplitude (distinct from the Helmholtz potential amplitude
$A$ in Section~\ref{sec:wkb-hom} and the normalized dispersion coefficient $A$
in \eqref{eq:ABC}). Where local notation reuses standard symbols across
independent sections---specifically $\psi$ (S-wave potential in
Section~\ref{sec:wkb-hom} vs.\ relative azimuth $\theta-\phi$ in
Section~\ref{sec:2psi}) and $W$ (vertical Rayleigh eigenfunction in
Section~\ref{sec:layered-rayleigh}, transformed Love eigenfunction and radial
toroidal displacement in Section~\ref{sec:love}, and Monge area factor in
Appendix~\ref{app:curv})---each
is explicitly defined at first appearance within its section.

\subsection{Unified coordinates, kinematics, and stresses}
\label{sec:kinematics}

\begin{figure}[!htbp]
\centering
\includegraphics[width=0.98\linewidth]{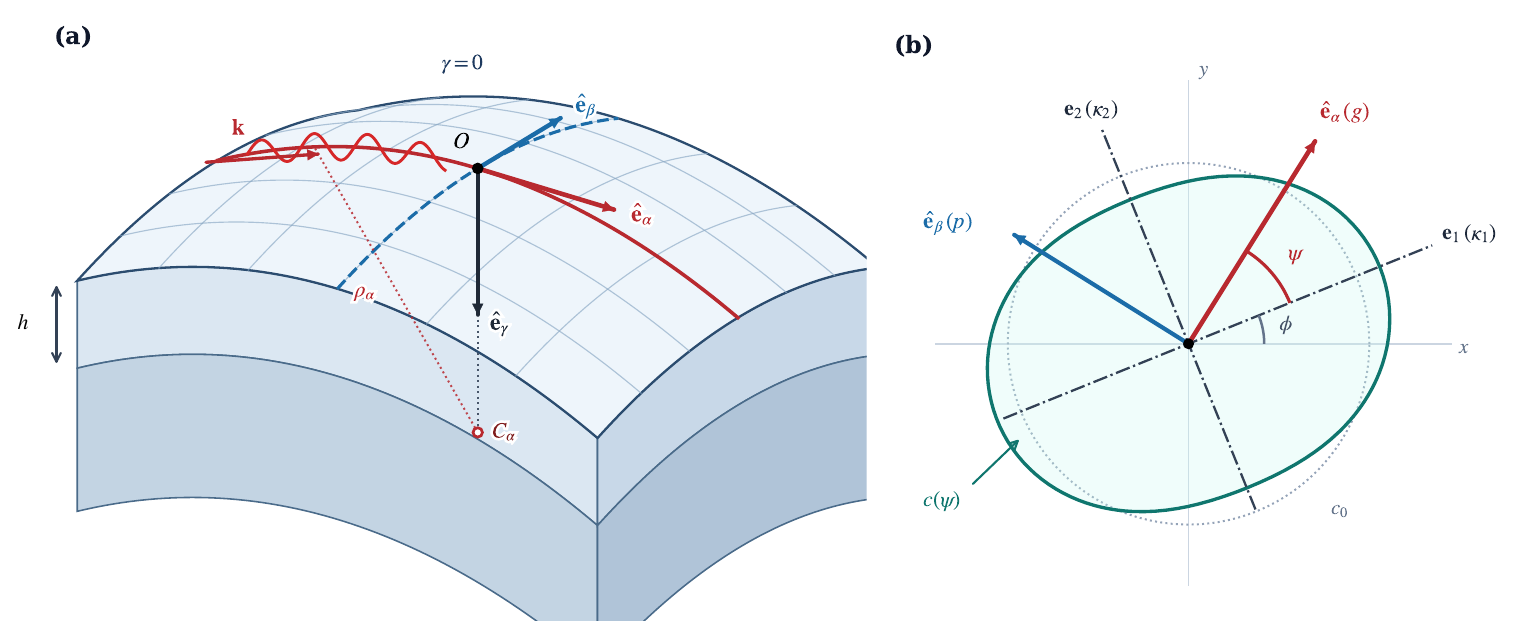}
\caption{Geometric setup and curvilinear coordinate convention for surface
waves on a smooth curved traction-free boundary ($\gamma=0$).
\textbf{(a)}~Orthogonal curvilinear triad $(\hat{\mathbf{e}}_\alpha,
\hat{\mathbf{e}}_\beta, \hat{\mathbf{e}}_\gamma)$ at a surface point $O$:
$\alpha$ follows the propagation geodesic (normal curvature
$g=1/\rho_\alpha$), $\beta$ is the transverse orthogonal coordinate (normal
curvature $p=1/\rho_\beta$), and $\gamma \ge 0$ points \emph{into} the elastic
solid (which may be homogeneous or vertically stratified with
$\lambda(\gamma),\mu(\gamma),\rho(\gamma)$). Convex surfaces whose centers of
curvature (e.g., $C_\alpha$) lie inside the solid have $g,p > 0$.
\textbf{(b)}~Local tangent plane showing the principal curvature axes
$\mathbf{e}_1\,(\kappa_1)$ and $\mathbf{e}_2\,(\kappa_2)$, the propagation
azimuth $\psi$ relative to $\mathbf{e}_1$, Euler's curvature relations, and
the resulting curvature-induced $2\psi$ apparent azimuthal anisotropy lobe.}
\label{fig:geom}
\end{figure}

We adopt orthogonal curvilinear coordinates $(\alpha,\beta,\gamma)$ with the
free surface at $\gamma=0$ and $\gamma \ge 0$ pointing \emph{into} the elastic
solid (Fig.~\ref{fig:geom}), consistent with standard seismological depth
coordinates and the layered formulations of
Sections~\ref{sec:layered-rayleigh} and~\ref{sec:love}.

 For a smooth convex surface with normal curvatures $g = 1/\rho_\alpha > 0$ along propagation ($\alpha$) and $p = 1/\rho_\beta > 0$ transverse to propagation ($\beta$)---throughout, subscripted $\rho_\alpha,\rho_\beta$ denote normal radii of curvature whereas unadorned $\rho$ denotes mass density---the parallel-surface metric along principal curvature directions (and in the canonical constant-curvature sphere and cylinder geometries) is diagonal:
\begin{equation}\label{eq:metric}
\dd s^2 = h_\alpha^2\,\dd\alpha^2 + h_\beta^2\,\dd\beta^2 + \dd\gamma^2,
\qquad
h_\alpha = 1 - g\gamma,\quad h_\beta = 1 - p\gamma,\quad h_\gamma = 1.
\end{equation}
On a general smooth 3-D surface at an arbitrary non-principal propagation
azimuth, the second fundamental form in the ray-aligned orthonormal tangent
frame is $\mathbf{B} = \bigl(\begin{smallmatrix} g & \tau \\ \tau & p \end{smallmatrix}\bigr)$
with off-diagonal geodesic torsion (twist) $\tau \ne 0$, so the exact
parallel-surface metric $\mathbf{G}(\gamma) = (\mathbf{I} - \gamma\mathbf{B})^T(\mathbf{I} - \gamma\mathbf{B})$
acquires a first-order off-diagonal component
$G_{\alpha\beta} = -2\gamma\tau + O(\gamma^2|\mathbf{B}|^2)$, contributing
$2 G_{\alpha\beta}\,\dd\alpha\,\dd\beta = -4\gamma\tau\,\dd\alpha\,\dd\beta$
to the line element $\dd s^2$ (alongside surface-frame connection and
curvature-gradient terms neglected in the locally frozen approximation). Crucially, however, for an isotropic
stratified medium and a simple, isolated local Rayleigh or Love modal branch,
reflection across the sagittal plane ($\beta \to -\beta$) reverses the sign of
$\tau$ while preserving opposite transverse parity of the P--SV and SH
eigenfunctions; consequently, any first-order \emph{diagonal eigenvalue}
contribution linear in $\tau$ vanishes identically by symmetry, so the frozen
diagonal metric \eqref{eq:metric} yields the exact first-order local modal
wavenumber perturbation $\delta k(\omega; g, p)$ at arbitrary azimuth (whereas
$\tau$ can still enter off-diagonal eigenfunction mixing or coupled-mode
splitting near degeneracies, as discussed in Section~\ref{sec:limitations}).
For a plane-strain Rayleigh wave ($\partial_\beta\equiv 0$, $u_\beta\equiv 0$),
the linear strains at any depth $\gamma$ are
\begin{align}
\varepsilon_{\alpha\alpha} &= \frac{1}{h_\alpha}\bigl(\partial_\alpha u_\alpha - g\,u_\gamma\bigr), \label{eq:eaa}\\
\varepsilon_{\beta\beta}   &= -\frac{p}{h_\beta}\,u_\gamma, \label{eq:ebb}\\
\varepsilon_{\gamma\gamma} &= \partial_\gamma u_\gamma, \label{eq:egg}\\
2\varepsilon_{\alpha\gamma} &= \partial_\gamma u_\alpha + \frac{g}{h_\alpha}\,u_\alpha + \frac{1}{h_\alpha}\partial_\alpha u_\gamma. \label{eq:eag}
\end{align}
By Hooke's law, the traction components on the free surface $\gamma=0$ are
\begin{equation}\label{eq:stresses}
\sigma_{\gamma\gamma} = \lambda\bigl(\varepsilon_{\alpha\alpha} + \varepsilon_{\beta\beta}\bigr) + (\lambda+2\mu)\,\varepsilon_{\gamma\gamma},
\qquad
\sigma_{\alpha\gamma} = 2\mu\,\varepsilon_{\alpha\gamma}.
\end{equation}
Retaining the complete $(\lambda+2\mu)\,\varepsilon_{\gamma\gamma}$ term (rather
than $2\mu\,\varepsilon_{\gamma\gamma}$) is essential to recover the flat-surface
Rayleigh secular equation.

\subsection{WKB depth equation and boundary-condition matrices}
\label{sec:wkb-hom}

Using the Helmholtz decomposition $\bm{u} = \grad\phi - \curl(\psi\,\hat{\bm{e}}_\beta)$
with $\phi = A\,e^{ik\alpha}U_L(\gamma)$ and $\psi = B\,e^{ik\alpha}U_T(\gamma)$,
the scalar potential equations reduce to first order in curvature to the depth
ordinary differential equation (ODE)
\begin{equation}\label{eq:depth-ode}
U'' - m\,U' + \bigl(k_b^2 - k^2\bigr)\,U - 2\,g\,k^2\,\gamma\,U = 0,
\qquad m = g + p,\quad k_b = \frac{\omega}{c_b}\;\;(b=L,S).
\end{equation}
A critical distinction from \citet{Jin2005} and \citet{Zhang2020} is that the
exact curvilinear Laplacian produces the curvature \emph{sum} $m = g + p$ in
\eqref{eq:depth-ode}, whereas those studies replace $m$ with the curvature
difference $n = g - p$ (and \citet{Biryukov1995} drop $p$ from the depth ODE
altogether).

Evaluating $\sigma_{\gamma\gamma} = 0$ and $\sigma_{\alpha\gamma} = 0$ at
$\gamma=0$ yields a $2\times 2$ homogeneous system $M(k,g,p)\,(A,B)^T = 0$.
In particular, substituting \eqref{eq:eaa}--\eqref{eq:egg} into
\eqref{eq:stresses} shows that the $\lambda$ terms cancel identically in the
off-diagonal normal-stress element $M_{12}$, giving $M_{12} = 2\mu\,ik(g-U_T')$
in outward-normal notation, or $-2\mu\,ik(U_T'+g)$ in inward-normal
circumferential form. For the two canonical cylinder geometries at $\omega=1$
($\nu=0.25$, $\lambda=\mu=1$, $c_L=\sqrt{3}$, $c_S=1$, flat-surface root
$c_R = 0.9194016868$, $k_0 = 1.0876638736$):
\begin{itemize}
  \item \textbf{Circumferential propagation ($p=0, g=1/a$):} With inward
  depth $\gamma = a - r \ge 0$, $U_b' = -q_b + \tfrac{1}{2}g - \tfrac{g k^2}{2 q_b^2}$
  and $U_b'' = q_b^2 - g q_b$ ($q_b = \sqrt{k^2-k_b^2}$), the determinant
  $\det M_{\text{circ}} = 0$ with
  $M_{11}=(\lambda+2\mu)U_L''+\lambda(-k^2-g U_L')$,
  $M_{12}=-2\mu ik(U_T'+g)$, $M_{21}=-2\mu ik(U_L'+g)$,
  $M_{22}=\mu(-U_T''-k^2-g U_T')$ yields
  \begin{equation}\label{eq:D1}
  D_1 = \left.\frac{\partial k}{\partial g}\right|_{g=0} = -1.913904592,
  \qquad a_\alpha = -D_1 = +1.913904592.
  \end{equation}
  \item \textbf{Axial propagation ($g=0, p=1/a$):} With outward depth
  $r = a + \gamma$ ($\gamma\le 0$), $U_b' = q_b - \tfrac{1}{2}p$ and
  $U_b'' = q_b^2 - p q_b$, the determinant $\det M_{\text{axial}} = 0$ with
  $M_{11}=(\lambda+2\mu)U_L''+\lambda(-k^2+p U_L')$,
  $M_{12}=-2\mu ik U_T'$, $M_{21}=+2\mu ik U_L'$,
  $M_{22}=\mu(k^2-p^2+p U_T'+U_T'')$ yields
  \begin{equation}\label{eq:D2}
  D_2 = \left.\frac{\partial k}{\partial p}\right|_{p=0} = +0.134321241,
  \qquad a_\beta = -D_2 = -0.134321241.
  \end{equation}
\end{itemize}
Expanding $\det M = 0$ analytically to $O(g,p)$ yields the closed-form
expressions for arbitrary Poisson's ratio $\nu$ (matching \citet{Babich1962}
and \citet{Biryukov1995}, Eq.~9.3.1; cf.\ exact arbitrary-$\nu$ half-space
solutions in \citet{Hu2024BSSA}):
\begin{equation}\label{eq:D1D2-closed}
a_\alpha = -D_1 = -\frac{A_1}{2 B_0}, \qquad
a_\beta = -D_2 = -\frac{G_1}{2 B_0},
\end{equation}
where, in terms of $\eta = c_S/c_L = \sqrt{(1-2\nu)/(2-2\nu)}$,
$\xi_0 = c_R/c_S$, $s_p = \sqrt{1-\eta^2\xi_0^2}$, and
$s_s = \sqrt{1-\xi_0^2}$,
\begin{align}\label{eq:A1G1B0}
A_1 &= \frac{8 s_p^2}{s_s} + \frac{2 s_s}{s_p^2} - 8 s_s - \frac{2}{s_s}, \qquad
G_1 = 2 s_p(1 - \xi_0^2) - 2 s_s, \\
B_0 &= 4(2 - \xi_0^2) - 4 s_p s_s\!\left(\frac{1}{2 s_s^2} + \frac{1}{2 s_p^2} + 1\right). \label{eq:B0}
\end{align}
Note that the opposite leading signs of $U_b'$ in these two classical cylinder
derivations reflect only the opposite choice of inward vs.\ outward depth
coordinate; in Section~\ref{sec:layered-rayleigh} we eliminate this duality
entirely via a single unified variational formulation in inward depth
$\gamma \ge 0$ that reproduces both \eqref{eq:D1} and \eqref{eq:D2}
simultaneously.

Converting to the normalized dispersion coefficients of \citet{Jin2005} and
\citet{Zhang2020}, where $C_0 = 2(3c_R^2-5c_S^2)$, $A = 2 C_0 D_1$, and
$B = 2 C_0 D_2$, gives at $\nu=0.25$:
\begin{equation}\label{eq:ABC}
\frac{A}{c_R^2} = +22.3166, \qquad
\frac{B}{c_R^2} = -1.5662, \qquad
\frac{C_0}{c_R^2} = -5.8301, \qquad
\theta_0 = \arctan\sqrt{-A/B} = 75.16^\circ.
\end{equation}

\section{Exact Spherical and Cylindrical Benchmarks, Literature Audit, and Apparent \texorpdfstring{$2\psi$}{2psi} Anisotropy}
\label{sec:audit}

\subsection{Three-geometry exact analytical benchmark triad}
\label{sec:three-geom}

\begin{figure}[!htbp]
\centering
\includegraphics[width=\linewidth]{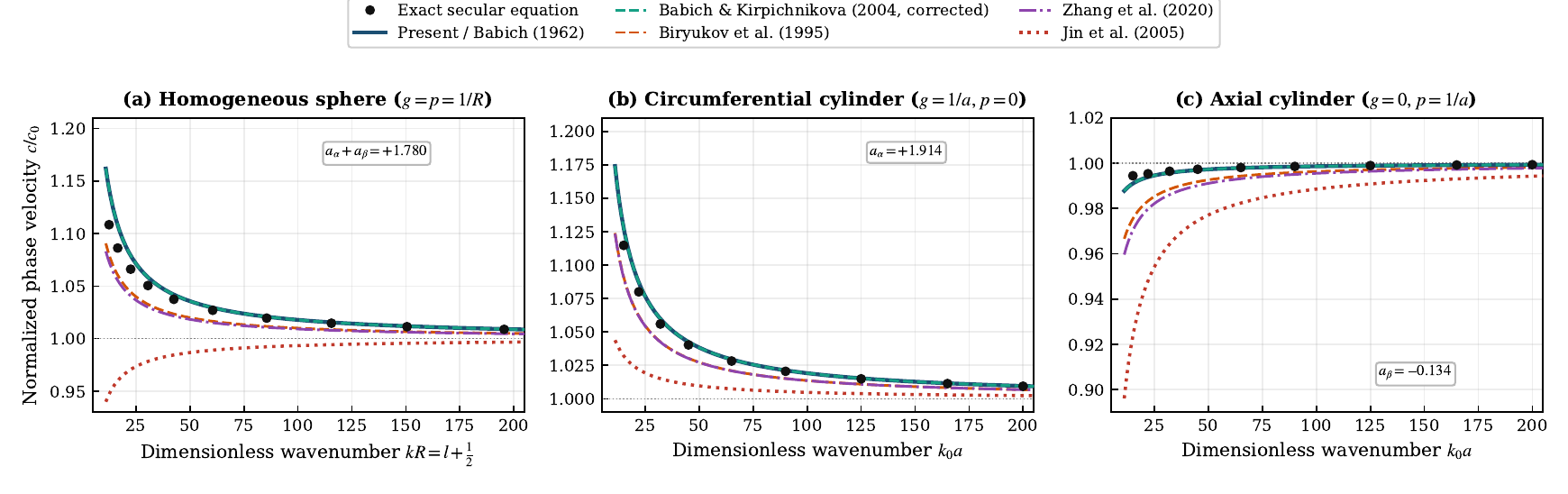}
\caption{Three-geometry exact analytical validation for homogeneous Rayleigh
waves ($\nu=0.25$), comparing normalized phase velocity $c/c_0$ from exact
secular equations (black circles) against published first-order curvature
formulas across all three canonical geometries:
(a)~homogeneous elastic sphere ($g=p=1/R$, testing $a_\alpha+a_\beta$ against
exact spheroidal free-oscillation modes);
(b)~circumferential cylinder ($g=1/a,\, p=0$, isolating $a_\alpha$ against the
exact Bessel secular equation, where \citet{Babich2004} coincides with the
exact curve); and
(c)~axial cylinder ($g=0,\, p=1/a$, isolating $a_\beta$ against the exact
Pochhammer--Chree secular equation, where the corrected Eq.~(10.20) of
\citet{Babich2004} coincides with the exact curve, whereas \citet{Biryukov1995},
\citet{Zhang2020}, and \citet{Jin2005} overestimate $|a_\beta|$ by
$2.7\times$--$8.5\times$).}
\label{fig:three-geom}
\end{figure}

To verify $a_\alpha$, $a_\beta$, and their isotropic sum $a_\alpha + a_\beta$
independently without relying on numerical wavefield approximations, we
evaluate exact elastodynamic secular equations across three canonical
constant-curvature geometries at $\nu = 0.25$ ($v_p/v_s = \sqrt{3}$, planar
Rayleigh speed $c_0 = 0.91940169\,v_s$):

\begin{enumerate}
  \item \textbf{Homogeneous elastic sphere ($g = p = 1/R$, isolating $a_\alpha + a_\beta$):}
  For spheroidal free oscillations of angular degree $l$ on a solid sphere of
  radius $R$ \citep{Love1911,Ewing1957,Pekeris1958,Dahlen1998,Kirpichnikova2010}, expressing
  the radial and tangential tractions at $r = R$ in terms of the dimensionless
  logarithmic derivative $D_l(z) = z j_l'(z)/j_l(z) = l - z j_{l+1}(z)/j_l(z)$
  yields the overflow-free exact secular determinant
  \begin{equation}\label{eq:sph-secular}
  \mathcal{D}_{\mathrm{sph}}(\omega, l)
  = \bigl[(2L - y^2) - 4 D_p\bigr]\bigl[(2L - 2 - y^2) - 2 D_s\bigr]
  - 4L(D_p - 1)(D_s - 1) = 0,
  \end{equation}
  where $L = l(l+1)$, $x = \omega R / v_p$, $y = \omega R / v_s$,
  $D_p = D_l(x)$, and $D_s = D_l(y)$, with $j_{l+1}(z)/j_l(z)$ evaluated via
  Lentz's continued fraction for arbitrarily large $l$. Using Jeans'
  asymptotic surface wavenumber $k = (l + \tfrac{1}{2})/R$ (which agrees with
  $\sqrt{l(l+1)}/R$ to $O((kR)^{-2})$), the fundamental spheroidal phase
  velocity $c = \omega/k$ satisfies
  $kR\,(c/c_0 - 1) = +1.6815$ at $l=100$, $+1.7674$ at $l=1000$, and
  $+1.7771$ at $l=5000$, converging monotonically as $O((kR)^{-1})$ to the
  exact first-order sum $a_\alpha + a_\beta = +1.779583$
  (Fig.~\ref{fig:three-geom}a).

  \item \textbf{Circumferential circular cylinder ($g = 1/a,\; p = 0$, isolating $a_\alpha$):}
  For Rayleigh waves propagating around the circumference of a solid cylinder
  of radius $a$, the exact Bessel secular equation of order $\nu = ka$ yields
  $(k(g) - k_0)/g \to D_1 = -1.91390$ as $g = 1/a \to 0$
  (Fig.~\ref{fig:three-geom}b), confirming $a_\alpha = +1.91390$ to better
  than $0.01\%$ (for $k_0 a \gtrsim 6\times 10^4$). For concave boundaries ($g<0$, borehole), linear scaling
  holds to $O(g^2)$ with relative error $<3\times 10^{-9}$ at $|g|=10^{-5}$.

  \item \textbf{Axial circular cylinder ($g = 0,\; p = 1/a$, isolating $a_\beta$):}
  For axisymmetric axial propagation governed by the Pochhammer--Chree
  frequency equation \citep{Ewing1957,Achenbach1999} in terms of modified
  Bessel ratios $I_0(q_b a)/I_1(q_b a)$, the effective slope
  $d_2(X) = a(k - k_0) = X\,[k(X) - c_S/c_R]$ (with dimensionless wavenumber
  $k(X) = k/k_S$) converges cleanly as $O(X^{-1})$ ($X = k_S a$) to
  $D_{2,\infty} = +0.134321$ (Fig.~\ref{fig:three-geom}c; tabulated in
  Appendix~\ref{app:d2conv}), confirming $a_\beta = -0.134321$. In the
  frozen diagonal channel, mixed curvature $(g,p\neq 0)$ satisfies linear
  additivity to $3.1\times 10^{-9}$ at $g=10^{-5},\,p=7\times 10^{-6}$
  (Appendix~\ref{app:mixed}).
\end{enumerate}

Fig.~\ref{fig:three-geom}a immediately demonstrates the diagnostic power of
the homogeneous sphere benchmark across $kR \in [10, 200]$ (cf.\ the exact
cylindrical and spherical comparisons of \citet{Kirpichnikova2010}): the exact
spheroidal phase velocity always exceeds the flat Rayleigh speed ($c/c_0 > 1$)
and tracks the present/\citet{Babich1962} prediction closely, whereas
\citet{Biryukov1995} (Eq.~9.2.11) and \citet{Zhang2020} underestimate the
shift by nearly a factor of two, and the printed formula of \citet{Jin2005}
predicts $c/c_0 < 1$ (opposite sign). From finite-$k_0 R$ convergence across
these three constant-curvature geometries, achieving $\sim 1\%$ accuracy in
the first-order curvature \emph{coefficient} requires $k_0 a \gtrsim 500$
circumferentially and $X = k_S a \gtrsim 400$ ($k_0 a \gtrsim 435$)
transversely (at $X=100$, the axial coefficient residual in
Table~\ref{tab:d2conv} is $4.1\%$), whereas for the \emph{total} phase
velocity in these homogeneous benchmarks, $k_0 R \sim 10\text{--}20$
corresponds illustratively to $|\delta c|/c_0 \lesssim 10\%$ (separate
tangential slow-variation and localization conditions are required on
variable-curvature surfaces; see Section~\ref{sec:limitations}).

\subsection{Systematic audit of published formulations}
\label{sec:lit-audit}

\begin{figure}[!htbp]
\centering
\includegraphics[width=0.98\linewidth]{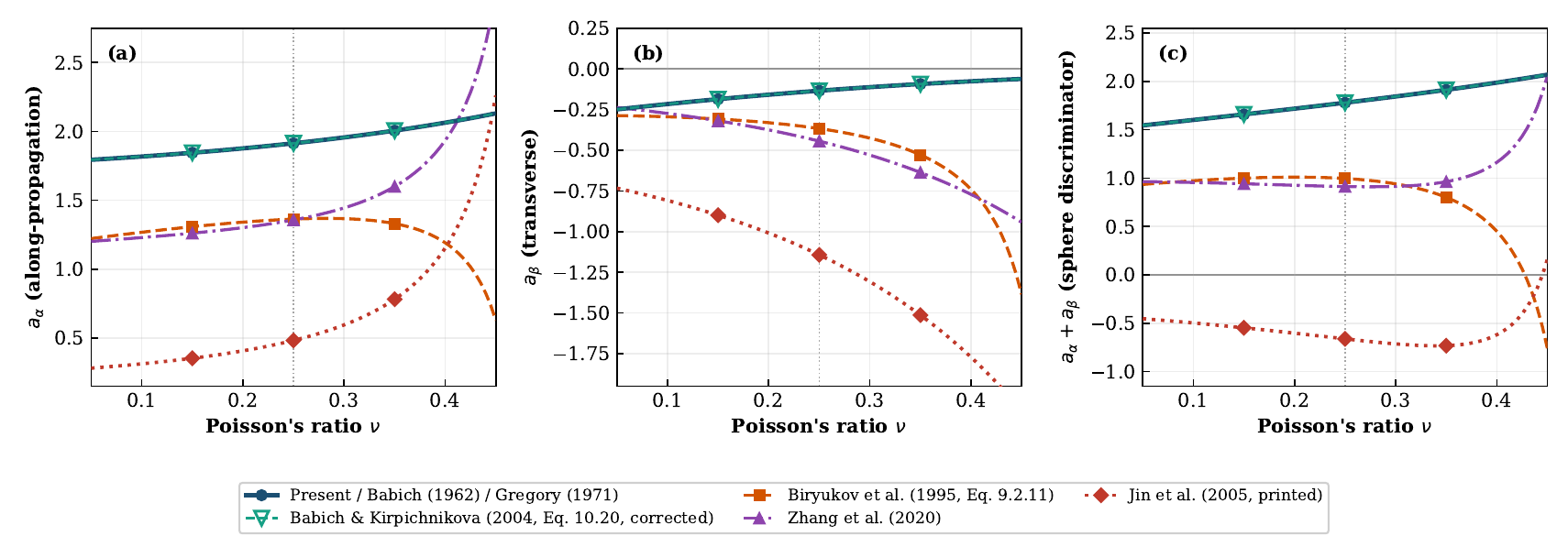}
\caption{Homogeneous Rayleigh-wave curvature coefficients as a function
of Poisson's ratio $\nu\in[0.05,0.45]$, comparing our exact variational
solution (solid curves, coinciding with \citet{Babich1962} and
\citet{Gregory1971}) against published formulations evaluated across $\nu$
(dashed/dotted curves, with markers at $\nu=0.15, 0.25, 0.35$ and vertical
dotted line at the canonical $\nu=0.25$ matching Table~\ref{tab:audit}):
(a) along-propagation $a_\alpha$, (b) transverse $a_\beta$, and (c) isotropic
sphere discriminator $a_\alpha+a_\beta$.}
\label{fig:poisson}
\end{figure}

Table~\ref{tab:audit} and Fig.~\ref{fig:poisson} summarize a complete
comparison across six published treatments and our derivation at $\nu=0.25$,
alongside the exact dependence of $a_\alpha(\nu)$, $a_\beta(\nu)$, and the
isotropic sphere discriminator $a_\alpha + a_\beta$ over $\nu\in[0.05, 0.45]$.

\begin{table}[!htbp]
\centering
\caption{Audit of published Rayleigh-wave curvature sensitivity coefficients
at $\nu=0.25$, compared with the exact asymptotic limits of spherical and
cylindrical secular equations (explicit audited formulas and structural defect
summary are compiled in Appendix~\ref{app:lit-formulas}). ``Max error'' gives
the worst-case ratio relative to exact $a_\beta$, except for
\citet{Jin2005} (claimed $B'$), which reports the $a_\alpha$ ratio (its
sphere sum is $5.4\times$ low). Entries marked $<10^{-10}$ compare the
asymptotic coefficients.}
\label{tab:audit}
\resizebox{\linewidth}{!}{%
\begin{tabular}{lccccc}
\toprule
Formulation & $a_\alpha$ & $a_\beta$ & $a_\alpha+a_\beta$ & Sphere sign & Max error \\
\midrule
Exact sphere \& cylinder & $+1.91390$ & $-0.13432$ & $+1.77958$ & positive & reference \\
\citet{Babich1962} & $+1.91390459$ & $-0.13432124$ & $+1.77958$ & positive & $<10^{-10}$ \\
\citet{Gregory1971} & $+1.91390459$ & $-0.13432124$ & $+1.77958$ & positive & $<10^{-10}$ \\
\textbf{Present work (WKB \& var.)} & $+1.91390459$ & $-0.13432124$ & $+1.77958$ & positive & $<10^{-10}$ \\
\citet{Biryukov1995} (Eq.~9.2.11) & $+1.36345$ & $-0.36697$ & $+0.99647$ & positive & $2.7\times$ \\
\citet{Babich2004} (Eq.~10.20, corrected) & $+1.91390459$ & $-0.13432124$ & $+1.77958$ & positive & $<10^{-10}$ (typo fixed) \\
\citet{Jin2005} (printed $B'$) & $+0.48217$ & $-1.14292$ & $-0.66075$ & \emph{wrong} & $8.5\times$ \\
\citet{Jin2005} (claimed $B'$) & $+0.48217$ & $-0.15482$ & $+0.32735$ & positive & $4.0\times$ ($a_\alpha$) \\
\citet{Zhang2020} & $+1.35728$ & $-0.44423$ & $+0.91305$ & positive & $3.3\times$ \\
\bottomrule
\end{tabular}}
\end{table}

Four specific error mechanisms emerge from this audit:
\begin{enumerate}
  \item \textbf{\citet{Biryukov1995} (Chapter~9):} As an explicit estimation
  simplification in passing from their Eq.~(9.2.4) to Eq.~(9.2.5), their
  parabolic-equation derivation drops all transverse curvature ($\rho_v$) terms
  and the $\rho_u$ normal-derivative curvature terms from the depth ODE,
  yielding Eq.~(9.2.11) with $a_\alpha=+1.363$ ($29\%$ low) and
  $a_\beta=-0.367$ ($2.7\times$ too large). They explicitly note this
  approximation and reproduce the exact formulas of \citet{Babich1962} in their
  Eq.~(9.3.1), which agree with the cylinder ground truth to $10^{-10}$ and are
  consistent with their worked example ($J\approx-0.13$ at $k_0 R=30$).
  \item \textbf{\citet{Jin2005}:} Earlier commentary by \citet{Krylov2010}
  noted overlap with \citet{Biryukov1995}; our first-principles audit
  identifies two independent quantitative defects. First, the
  printed $B'$ expression in their Eq.~(23) evaluates to
  $B'\approx-13.33\,c_R^2$, contradicting the value $B'=-1.80527\,c_R^2$
  used in their own Example~1 calculations; this typographical error alone
  causes the qualitative sphere-sign failure ($a_\alpha+a_\beta=-0.661<0$).
  Second, substituting $n=g-p$ for $m=g+p$ in the depth ODE (their Eqs.~6--10)
  leaves $A'$ structurally $4\times$ too small ($+5.62\,c_R^2$ vs.\ exact
  $+22.32\,c_R^2$), so even after fixing the $B'$ typo their sphere shift
  ($+0.327$) recovers only $18\%$ of the exact value ($+1.780$).
  \item \textbf{\citet{Zhang2020}:} Shares the $n=g-p$ depth-ODE error in their
  Eqs.~(7)--(8), leading to local asymptotic dispersion coefficients (their
  Eqs.~22--27) that underestimate $a_\alpha$ by $29\%$ ($+1.357$) and
  overestimate $|a_\beta|$ by $3.3\times$ ($-0.444$), yielding a zero-crossing
  angle of $60.2^\circ$ (reported as $60^\circ$) instead of $75.16^\circ$
  (this discrepancy pertains specifically to the local asymptotic coefficients;
  \citet{Zhang2020} separately discuss finite-source diffraction effects in
  ultrasonic measurements).
  \item \textbf{\citet{Babich2004}:} This later boundary-layer reformulation
  by the same authors (N.\ Ya.\ Kirpichnikova, formerly published as
  N.\ Ya.\ Rusakova) addresses the same physical problem as \citet{Babich1962}
  (their criticism of an absent Berry phase---the first-order geometric phase
  induced in the asymptotic transport equation by local surface-frame rotation,
  which contributes directly to the curvature velocity shift---targets the
  complex-ray theory of \citet{Keller1964}, not the 1962 transport-equation
  treatment). Its
  transport coefficients $A$ and $C$ match the 1962 paper to machine
  precision, preserving $a_\alpha = +1.91390$. However, the published
  Eq.~(10.20) flips a sign in the transverse coefficient $D$, printing
  $(\zeta_2/4)(1/b^4 - 4/c^4)$ in place of $(\zeta_2/4)(1/b^4 + 4/c^4)$. If evaluated literally, this sign flip yields $a_\beta = +0.34239$ (reversing
  the sign of the transverse shift and overestimating $|a_\beta|$ by $2.5\times$);
  once this typographical sign is corrected, the formulation matches the exact
  coefficients to machine precision (as tabulated and plotted as ``corrected''
  in Table~\ref{tab:audit} and Fig.~\ref{fig:poisson}).
\end{enumerate}

\subsection{Local \texorpdfstring{$2\psi$}{2psi} apparent azimuthal anisotropy}
\label{sec:2psi}

On a general smooth 3-D topographic surface $z = h(x,y)$ with principal
curvatures $\kappa_1, \kappa_2$ (convex-positive convention; explicit
differential-geometry formulas are summarized in Appendix~\ref{app:curv}) and
principal direction $\phi$ associated with $\kappa_1$, Euler's theorem gives
the along-propagation and transverse normal curvatures for a ray at azimuth
$\theta$:
\begin{equation}\label{eq:euler}
g(\theta) = \kappa_1 \cos^2(\theta - \phi) + \kappa_2 \sin^2(\theta - \phi),
\qquad
p(\theta) = \kappa_1 \sin^2(\theta - \phi) + \kappa_2 \cos^2(\theta - \phi).
\end{equation}
Substituting \eqref{eq:euler} into the first-order phase-velocity law
$c(\theta) = c_0\bigl[1 + (a_\alpha g + a_\beta p)/k_0\bigr]$ recasts the
local two-curvature angular dependence---previously formulated for homogeneous
curved waveguides via Euler's theorem \citep{Biryukov1995,Krylov2019}---into
the canonical seismological $2\psi$ apparent azimuthal anisotropy form in the
local tangent plane (with relative tangent-plane azimuth
$\psi \equiv \theta - \phi$) \citep[cf.\ surface-wave azimuthal anisotropy
tomography in mountainous terrain,][]{Liu2019JGR}:
\begin{equation}\label{eq:2psi}
c(\theta) = \tilde{c}_0 + A_{2\psi}\cos 2(\theta - \phi),
\end{equation}
where the curvature-shifted local isotropic phase velocity $\tilde{c}_0$ and
apparent $2\psi$ anisotropy amplitude $A_{2\psi}$ are
\begin{equation}\label{eq:2psi-params}
\tilde{c}_0 = c_0\!\left[1 + \frac{a_\alpha + a_\beta}{2k_0}(\kappa_1 + \kappa_2)\right],
\qquad
A_{2\psi} = c_0\,\frac{a_\alpha - a_\beta}{2k_0}(\kappa_1 - \kappa_2).
\end{equation}
Two physical consequences follow immediately from \eqref{eq:2psi-params}:
(i) The isotropic velocity shift is controlled by the mean curvature
$H = (\kappa_1 + \kappa_2)/2$ weighted by $a_\alpha + a_\beta$, which is why
a sphere ($\kappa_1 = \kappa_2 = 1/R$) produces purely isotropic dispersion
($A_{2\psi} = 0$); (ii) the $2\psi$ apparent anisotropy is driven by the principal
curvature difference $\kappa_1 - \kappa_2$ weighted by $a_\alpha - a_\beta$
(maximal on elongated ridges, valleys, and cylindrical slopes where
$|\kappa_1| \gg |\kappa_2|$). When extended to vertically heterogeneous
Earth models via Section~\ref{sec:layered-rayleigh}, replacing constant
$(a_\alpha, a_\beta)$ with frequency-dependent $a_\alpha(\omega), a_\beta(\omega)$
makes both $\tilde{c}_0(\omega)$ and $A_{2\psi}(\omega)$ strongly dispersive.
Because this curvature-induced $2\psi$ variation shares the same harmonic form
as weak intrinsic azimuthal anisotropy in Rayleigh-wave phase velocity and
ellipticity \citep[e.g.,][]{Hu2021GJI}, distinguishing topographic curvature
from structural anisotropy requires explicit geometric correction in surface-wave
imaging.
Equations~\eqref{eq:2psi}--\eqref{eq:2psi-params} provide the direct local
dispersion interface for curved-surface eikonal ray tracing and topographic
anisotropic tomography in a companion geophysical study.

\subsection{Application to canonical 3-D topographies}
\label{sec:3d-topo}

To illustrate the corrected formula on non-cylindrical 3-D surfaces, consider
a crustal half-space with $v_p=2800\text{ m/s}$ and $v_s=1500\text{ m/s}$,
which corresponds to Poisson's ratio $\nu \approx 0.29875$ ($0.2987478$) and
flat Rayleigh speed $c_R = 1390.8\text{ m/s}$. Evaluating our formulation at
this $\nu$ gives $a_\alpha = +1.9554$, $a_\beta = -0.1130$, and
$a_\alpha + a_\beta = +1.8424$.

Under our convex-positive curvature convention ($g,p > 0$ for convex
surfaces), an axisymmetric feature with $\kappa_1 = \kappa_2 = \kappa$ gives
$\delta c / c_R = (a_\alpha + a_\beta)\,\kappa / k_0$ (note that both
principal curvatures are already summed in $a_\alpha + a_\beta$, without an
extra factor of $2$). Table~\ref{tab:3d-topo} lists the resulting shifts for
a Gaussian hill $z=h_{\mathrm{top}}\exp[-(x^2+y^2)/(2\sigma^2)]$ ($h_{\mathrm{top}}=5\text{ km}$,
$\sigma=16\text{ km}$, summit curvature $\kappa = +h_{\mathrm{top}}/\sigma^2 = +1.953\times 10^{-5}\text{ m}^{-1}$),
the corresponding Gaussian valley ($\kappa = -1.953\times 10^{-5}\text{ m}^{-1}$),
the Earth sphere ($R=6371\text{ km}$), and a tightly curved $R=1\text{ km}$
cylinder where first-order perturbation theory breaks down ($k_0\rho \approx 1$).
Convex features consistently speed up the Rayleigh wave ($\delta c > 0$) while
concave valleys slow it down ($\delta c < 0$).

\begin{table}[!htbp]
\centering
\caption{First-order Rayleigh-wave curvature shifts on canonical 3-D surfaces
($v_p=2800\text{ m/s}$, $v_s=1500\text{ m/s}$, $\nu\approx 0.29875$,
$c_R=1391\text{ m/s}$, $a_\alpha=+1.9554$, $a_\beta=-0.1130$). The final row
($k_0\rho = 0.98 < 1$) is included as an explicit breakdown diagnostic where
the high-frequency assumption $k_0\rho \gg 1$ fails and linear perturbation
gives an unphysical shift.}
\label{tab:3d-topo}
\resizebox{\linewidth}{!}{%
\begin{tabular}{lcccc}
\toprule
Geometry & $\kappa_1,\;\kappa_2$ (m$^{-1}$) & $f$ (Hz) & $k_0\rho$ & $\delta c/c_R$ \\
\midrule
Gaussian hill (summit, convex) & $+1.95\times 10^{-5},\;+1.95\times 10^{-5}$ & $0.217$ & $50.2$ & $+3.67\%$ \\
Gaussian valley (bottom, concave) & $-1.95\times 10^{-5},\;-1.95\times 10^{-5}$ & $0.217$ & $50.2$ & $-3.67\%$ \\
Sphere ($R=6371$ km, convex) & $+1.57\times 10^{-7},\;+1.57\times 10^{-7}$ & $1.00$ & $2.88\times 10^4$ & $+0.0064\%$ \\
Sphere ($R=6371$ km, convex) & $+1.57\times 10^{-7},\;+1.57\times 10^{-7}$ & $0.01$ & $288$ & $+0.640\%$ \\
Cylinder ($R=1$ km, convex) & $+1.00\times 10^{-3},\;0$ & $0.217$ & $0.98$ & \emph{invalid} ($+199\%$) \\
\bottomrule
\end{tabular}}
\end{table}

\section{Variational Extension to Vertically Heterogeneous (Layered) Rayleigh Waves}
\label{sec:layered-rayleigh}

In realistic crustal and near-surface structures, elastic parameters
$\lambda(\gamma), \mu(\gamma), \rho(\gamma)$ vary strongly with depth. Because
Rayleigh eigenfunctions in layered media are frequency-dependent and cannot be
decomposed globally into constant-velocity Helmholtz potentials, the
homogeneous $2\times 2$ matrix approach of Section~\ref{sec:rayleigh-hom} does
not apply directly. Here we derive a general first-order variational integral
formulation valid for \emph{any} 1-D conformal layered or smoothly varying
elastic medium (with planar layered dispersion and eigenfunctions obtained via
standard matrix methods, e.g., \citet{Jiang2025EPS}). Because first-order
stationarity of the flat-surface Lagrangian $\mathcal{L}_0$ holds identically
for every simple, isolated trapped Rayleigh branch with nonzero group velocity
$U_g(\omega)$ satisfying the homogeneous traction-free boundary conditions and
exponential decay at depth, the resulting integrals
\eqref{eq:var-aa}--\eqref{eq:var-ab} apply formally to both fundamental and
isolated higher-mode (overtone) branches (only fundamental branches are
explicitly benchmarked below).

\subsection{Hamilton--Rayleigh variational formulation}
\label{sec:var-deriv}

Consider a vertically heterogeneous medium with $\lambda(\gamma)$,
$\mu(\gamma)$, and $\rho(\gamma)$ defined along the inward normal depth
$\gamma \ge 0$ of the curvilinear coordinate system \eqref{eq:metric}
(conformal, terrain-following layering). Writing the P-SV displacement field
in terms of real eigenfunctions $U(\gamma)$ and $W(\gamma)$,
\begin{equation}\label{eq:uw-ansatz}
u_\alpha(\alpha,\gamma,t) = i\,U(\gamma)\,e^{i(k\alpha-\omega t)},
\qquad
u_\gamma(\alpha,\gamma,t) = W(\gamma)\,e^{i(k\alpha-\omega t)},
\end{equation}
and expanding the exact curvilinear strains \eqref{eq:eaa}--\eqref{eq:eag} to
first order in $g$ and $p$ yields (omitting the common phase factor):
\begin{align}
\varepsilon_{\alpha\alpha} &= -k U - g\bigl(W + k\gamma U\bigr) + O(g^2), \label{eq:var-eaa}\\
\varepsilon_{\beta\beta}   &= -p W + O(p^2), \label{eq:var-ebb}\\
\varepsilon_{\gamma\gamma} &= W', \label{eq:var-egg}\\
2\varepsilon_{\alpha\gamma} &= i\Bigl[(U'+kW) + g\bigl(U + k\gamma W\bigr)\Bigr] + O(g^2). \label{eq:var-eag}
\end{align}

The cycle-averaged elastodynamic Lagrangian functional (dropping an overall
factor of $1/2$) is
\begin{equation}\label{eq:lagrangian}
\mathcal{L}(k,\omega; g,p)
= \int_0^\infty \bigl(T - V\bigr)\,h_\alpha(\gamma)\,h_\beta(\gamma)\,\dd\gamma = 0,
\end{equation}
where $T = \rho(\gamma)\,\omega^2\,(U^2+W^2)$ and the cycle-averaged strain
energy density is Hermitian,
$V = \operatorname{Re}(\boldsymbol{\sigma}^*:\boldsymbol{\varepsilon})$
(evaluating directly on the real eigenfunction amplitudes $U, W$ after
extracting the phase factors in \eqref{eq:uw-ansatz}).
Because the flat-surface eigenfunction $\bm{u}_0 = (U,W)$ renders
$\mathcal{L}_0$ stationary ($\delta\mathcal{L}_0/\delta\bm{u}_0 = 0$) with
free-surface traction and internal continuity conditions satisfied naturally,
the \emph{first-order contribution} of eigenfunction perturbations
$\delta\bm{u}$ to $\mathcal{L}$ vanishes identically (even though
$\delta\bm{u}$ itself is generally nonzero)---analogous to first-order
variational perturbation
frameworks for slightly anisotropic layered media, such as the azimuthal
dependence of Rayleigh-wave phase velocity and ellipticity \citep{Hu2021GJI}. Expanding $\mathcal{L}(k_0+\delta k,\omega;g,p)=0$ to
first order therefore requires only evaluating partial derivatives on the flat
1-D reference eigenfunctions:
\begin{equation}\label{eq:var-taylor}
\left.\frac{\partial\mathcal{L}_0}{\partial k}\right|_{k_0}\,\delta k
+ \left.\frac{\partial\mathcal{L}}{\partial g}\right|_{0}\,g
+ \left.\frac{\partial\mathcal{L}}{\partial p}\right|_{0}\,p = 0.
\end{equation}

By the standard surface-wave energy integral identity \citep{Takeuchi1972},
the wavenumber derivative is directly related to the flat-surface group
velocity $U_g(\omega) = \dd\omega/\dd k$:
\begin{equation}\label{eq:var-denom}
-\left.\frac{\partial\mathcal{L}_0}{\partial k}\right|_{k_0}
= \int_0^\infty \Bigl[2(\lambda+2\mu)k_0 U^2 - 2\lambda U W' + 2\mu W(U'+k_0 W)\Bigr]\dd\gamma
= 2\,\omega\,U_g(\omega)\int_0^\infty \rho(\gamma)\bigl(U^2 + W^2\bigr)\dd\gamma.
\end{equation}
Using the symmetry of the elasticity tensor,
$\delta V = 2\operatorname{Re}\bigl[(\boldsymbol{\sigma}^0)^*:\delta\boldsymbol{\varepsilon}\bigr]$
(with any common cycle-averaging factor cancelling from the stationary
functional $\mathcal{L}=0$),
together with $\partial_g(h_\alpha h_\beta)|_0 = \partial_p(h_\alpha h_\beta)|_0 = -\gamma$,
we define the flat-surface stress amplitudes
\begin{equation}\label{eq:flat-stress}
\tilde\sigma_{\alpha\alpha}^0 = -(\lambda+2\mu)k_0 U + \lambda W', \qquad
\tilde\sigma_{\beta\beta}^0   = -\lambda k_0 U + \lambda W', \qquad
\tilde\sigma_{\alpha\gamma}^0 = \mu(U' + k_0 W),
\end{equation}
and the flat-surface energy densities $T_0 = \rho\omega^2(U^2+W^2)$ and
$V_0 = (\lambda+2\mu)(k_0^2 U^2 + W'^2) - 2\lambda k_0 U W' + \mu(U'+k_0 W)^2$.
Substituting into \eqref{eq:var-taylor} yields the exact frequency-dependent
first-order curvature coefficients for any 1-D layered or vertically
heterogeneous Rayleigh mode:
\begin{align}
a_\alpha(\omega) &= \frac{\displaystyle\int_0^\infty \Bigl[\gamma\bigl(T_0 - V_0\bigr) - 2\,\tilde\sigma_{\alpha\alpha}^0\bigl(W + k_0\gamma U\bigr) + 2\,\tilde\sigma_{\alpha\gamma}^0\bigl(U + k_0\gamma W\bigr)\Bigr]\dd\gamma}{\displaystyle 2\,\omega\,U_g(\omega)\int_0^\infty \rho(\gamma)\bigl(U^2 + W^2\bigr)\dd\gamma}, \label{eq:var-aa}\\[6pt]
a_\beta(\omega) &= \frac{\displaystyle\int_0^\infty \Bigl[\gamma\bigl(T_0 - V_0\bigr) - 2\,\tilde\sigma_{\beta\beta}^0\,W\Bigr]\dd\gamma}{\displaystyle 2\,\omega\,U_g(\omega)\int_0^\infty \rho(\gamma)\bigl(U^2 + W^2\bigr)\dd\gamma}. \label{eq:var-ab}
\end{align}

Two structural features make \eqref{eq:var-aa}--\eqref{eq:var-ab} especially
powerful for seismology: (i) no depth derivatives of $\lambda, \mu, \rho$
appear anywhere in the integrands, so piecewise-constant $N$-layer models with
sharp velocity discontinuities require only piecewise integration without
interface correction terms; and (ii) both $a_\alpha(\omega)$ and
$a_\beta(\omega)$ are computed directly from standard 1-D flat-earth
eigenfunctions in milliseconds, without solving Airy equations or $4N$-dimensional
boundary matrices.

\subsection{Homogeneous half-space verification}
\label{sec:var-hom-check}

Substituting the exact flat homogeneous half-space eigenfunctions
$U(\gamma) = k_0 e^{-q_L\gamma} - q_T\frac{2k_0 q_L}{k_0^2+q_T^2}e^{-q_T\gamma}$
and
$W(\gamma) = -q_L e^{-q_L\gamma} + k_0\frac{2k_0 q_L}{k_0^2+q_T^2}e^{-q_T\gamma}$
into \eqref{eq:var-aa}--\eqref{eq:var-ab} with $U_g = c_R$ reproduces:
\begin{itemize}
  \item At $\nu=0.25$ ($v_p=\sqrt{3}, v_s=1$):
  $a_\alpha = +1.9139045921$, $a_\beta = -0.1343212415$;
  \item At $\nu\approx 0.29875$ ($v_p=2800, v_s=1500\text{ m/s}$):
  $a_\alpha = +1.9554126490$, $a_\beta = -0.1130057753$.
\end{itemize}
Both agree with the exact cylinder Bessel ground truth and \citet{Babich1962}
/ \citet{Gregory1971} to 12 significant figures, using a single unified
coordinate convention without any geometry-dependent sign switch.

\subsection{Canonical two-layer crustal model: dramatic Airy-phase deviation}
\label{sec:2layer-demo}

To quantify how vertical stratification alters curvature sensitivity, we
evaluate \eqref{eq:var-aa}--\eqref{eq:var-ab} on a canonical two-layer crustal
model consisting of a sedimentary layer ($h=1\text{ km}$, $v_{p1}=3.0\text{ km/s}$,
$v_{s1}=1.5\text{ km/s}$, $\rho_1=2.2\text{ g/cm}^3$, $\nu_1=0.333$) overlying
a crystalline basement half-space ($v_{p2}=6.0\text{ km/s}$,
$v_{s2}=3.464\text{ km/s}$, $\rho_2=2.7\text{ g/cm}^3$, $\nu_2=0.25$). The
flat-surface fundamental-mode eigenfunctions are solved from the exact
$6\times 6$ two-layer boundary-value problem (maximum boundary residual
$2.0\times 10^{-12}$, variational residual $|\mathcal{L}_0/(\partial V/\partial k)|<3.4\times 10^{-14}$).

\begin{figure}[!htbp]
\centering
\includegraphics[width=0.94\linewidth]{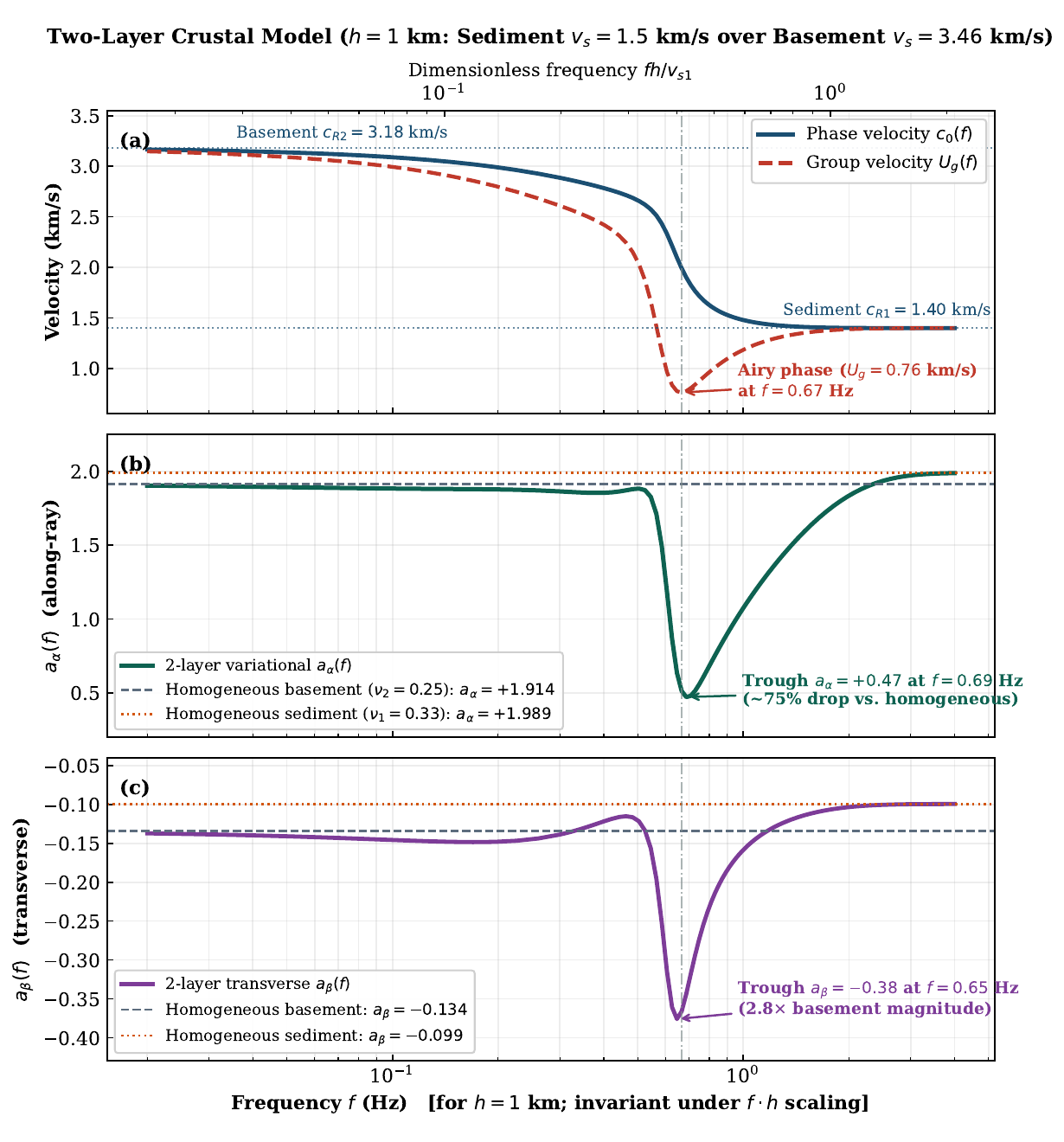}
\caption{Fundamental-mode Rayleigh-wave dispersion and variational curvature
coefficients for a two-layer crustal model ($h=1\text{ km}$ sedimentary layer
over basement half-space). (a) Phase velocity $c_0(f)$ and group velocity
$U_g(f)$, showing the Airy-phase minimum at $f=0.67\text{ Hz}$
($f h/v_{s1}=0.445$). (b) Along-propagation coefficient $a_\alpha(f)$,
exhibiting a $75\%$ trough near the Airy phase. (c) Transverse coefficient
$a_\beta(f)$, amplifying to $2.8\times$ the basement magnitude near the Airy
phase. Dashed and dotted horizontal lines mark the homogeneous basement and
sediment half-space limits.}
\label{fig:layered}
\end{figure}

Fig.~\ref{fig:layered} and Table~\ref{tab:2layer} reveal three striking
results:
\begin{enumerate}
  \item \textbf{Exact asymptotic limits:} At low frequencies ($f\to 0$,
  wavelength $\lambda \gg h$), $(a_\alpha, a_\beta)$ converge smoothly to the
  homogeneous basement values ($+1.914, -0.134$). At high frequencies
  ($f\to\infty$, $\lambda \ll h$), the wave traps in the sedimentary layer and
  converges to the homogeneous sediment values ($+1.989, -0.099$).
  \item \textbf{Strong deviation near the Airy phase:} Around the group-velocity
  minimum ($f h/v_{s1}\approx 0.43\text{--}0.46$, corresponding to
  $f\approx 0.65\text{--}0.69\text{ Hz}$ for $h=1\text{ km}$), eigenfunction
  redistribution within the low-velocity layer drives $a_\alpha$ down to
  $+0.472$ (a $75\%$ drop, $4\times$ smaller than the homogeneous basement
  value) while deepening $a_\beta$ to $-0.376$ ($2.8\times$ the basement
  magnitude and $3.8\times$ the sediment magnitude). The isotropic sphere
  combination $a_\alpha+a_\beta$ plunges from $+1.780$ to $+0.131$ (nearly a
  $14\times$ reduction), and the anisotropy ratio $|a_\alpha/a_\beta|$ drops
  from $14.2$ to $1.4$ at $f=0.69\text{ Hz}$ (or $1.26$ across the separate
  minima).
  \item \textbf{Implications for seismic tomography:} By $f\cdot h$ scaling,
  the strong-dispersion band $f h/v_{s1}\approx 0.3\text{--}0.8$ maps to
  $0.45\text{--}1.2\text{ Hz}$ for a $1\text{ km}$ basin and
  $0.015\text{--}0.04\text{ Hz}$ for a $30\text{ km}$ crust---precisely the
  core passbands of ambient-noise and regional surface-wave tomography.
  Applying homogeneous half-space curvature coefficients in these bands can
  overestimate along-ray curvature corrections by up to a factor of $4$ while
  underestimating transverse corrections by nearly a factor of $3$.
\end{enumerate}

\begin{table}[!htbp]
\centering
\caption{Selected values of fundamental-mode Rayleigh phase velocity $c_0$,
group velocity $U_g$, and curvature coefficients for the two-layer crustal
model ($h=1\text{ km}$).}
\label{tab:2layer}
\begin{tabular}{lcccccc}
\toprule
Regime & $f$ (Hz) & $f h/v_{s1}$ & $c_0$ (km/s) & $U_g$ (km/s) & $a_\alpha$ & $a_\beta$ \\
\midrule
Low-$f$ limit (basement) & $\to 0$ & $\to 0$ & $3.185$ & $3.185$ & $+1.914$ & $-0.134$ \\
Transition onset & $0.41$ & $0.27$ & $2.774$ & $2.401$ & $+1.855$ & $-0.120$ \\
Airy-phase trough ($a_\beta$ min) & $0.65$ & $0.43$ & $2.080$ & $0.770$ & $+0.611$ & $-0.376$ \\
Airy-phase trough ($a_\alpha$ min) & $0.69$ & $0.46$ & $1.892$ & $0.779$ & $+0.472$ & $-0.341$ \\
Post-Airy recovery & $1.00$ & $0.67$ & $1.479$ & $1.184$ & $+1.075$ & $-0.158$ \\
High-$f$ limit (sediment) & $\to\infty$ & $\to\infty$ & $1.399$ & $1.399$ & $+1.989$ & $-0.099$ \\
\bottomrule
\end{tabular}
\end{table}

\subsection{Exact two-layer sphere and cylinder validation}
\label{sec:2layer-sphere}

To verify the layered variational formulas
\eqref{eq:var-aa}--\eqref{eq:var-ab} directly on a strongly dispersive
stratified structure---analogous to the layered-sphere toroidal Love-wave
benchmark of Section~\ref{sec:love}---we compute exact fundamental-mode
spheroidal oscillations on a concentric two-layer elastic sphere of outer
radius $R$ ($g = p = 1/R$) sharing the identical crustal parameters as
Section~\ref{sec:2layer-demo} (a $h = 1\text{ km}$ sedimentary shell overlying
a homogeneous basement core of radius $R_1 = R - h$). Following the
self-gravitation-free spheroidal formulation of \citet{Takeuchi1972} and
\citet{Dahlen1998}, we integrate the exact fourth-order radial ODE system
across the outer shell $r \in [R_1, R]$ using fourth-order Runge--Kutta
($200$ steps, verified to $\sim 10^{-5}$ against $100$ steps), initialized at
$r = R_1$ from the two independent regular solid-core P- and S-wave spherical
Bessel solutions expressed in terms of the overflow-free logarithmic
derivatives $D_l(z) = l - z j_{l+1}(z)/j_l(z)$ (evaluated via Lentz's
continued fraction). Using Jeans' asymptotic surface wavenumber
$k = (l + \tfrac{1}{2})/R$ and setting the free-surface radial and tangential
traction determinant to zero at $r = R$ gives the exact effective sphere
coefficient $k_0 R\,(c/c_0 - 1)$, which approaches the isotropic sum
$a_\alpha(\omega) + a_\beta(\omega)$ as $R \to \infty$.

\begin{figure}[!htbp]
\centering
\includegraphics[width=\linewidth]{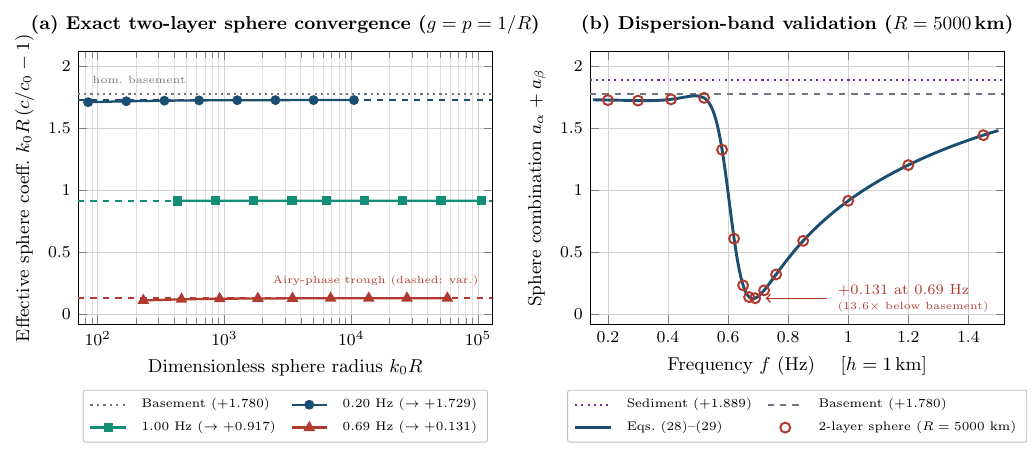}
\caption{Independent validation of the layered Rayleigh-wave variational
formulas \eqref{eq:var-aa}--\eqref{eq:var-ab} against exact concentric
two-layer sphere spheroidal modes ($h=1\text{ km}$ sedimentary shell over
basement core, $g=p=1/R$).
\textbf{(a)}~Monotonic $O((k_0 R)^{-1})$ convergence of the exact effective
sphere coefficient $k_0 R\,(c/c_0 - 1)$ toward the variational asymptotes
(dashed horizontal lines) at $f=0.20\text{ Hz}$ ($\to +1.7294$),
$f=1.00\text{ Hz}$ ($\to +0.9166$), and $f=0.69\text{ Hz}$ deep inside the
Airy-phase trough ($\to +0.1311$), compared with the homogeneous basement limit
($+1.780$, dotted).
\textbf{(b)}~Dispersion-band comparison of $a_\alpha + a_\beta$ across
$f\in[0.15,1.50]\text{ Hz}$: continuous variational curve (solid) vs.\ exact
two-layer sphere evaluations at $R=5000\text{ km}$ (open circles), capturing
the full $13.6\times$ plunge relative to the homogeneous basement limit.}
\label{fig:2layer-sphere}
\end{figure}

As shown in Fig.~\ref{fig:2layer-sphere} and Table~\ref{tab:2layer-sphere},
the exact two-layer sphere modes agree with the variational sum
$a_\alpha(\omega) + a_\beta(\omega)$ to $\le 0.0011$ across the entire
dispersion band already at $R = 5000\text{ km}$---including deep inside the
steep Airy-phase plunge where $a_\alpha + a_\beta$ drops by a factor of
$13.6$ relative to the homogeneous basement limit ($+0.131$ vs.\ $+1.780$).
Convergence is consistent with $O((k_0 R)^{-1})$ at all three tested frequencies:
at $f = 0.20\text{ Hz}$, the residual shrinks from $-0.0175$ at
$R = 200\text{ km}$ ($k_0 R = 84$) to $-0.00018$ at $R = 25{,}000\text{ km}$
($k_0 R = 10{,}509$); at the Airy-phase trough $f = 0.69\text{ Hz}$, it shrinks
from $-0.0182$ at $R = 100\text{ km}$ ($k_0 R = 229$) to $-7.0\times 10^{-5}$
at $R = 25{,}000\text{ km}$ ($k_0 R = 57{,}299$); and at $f = 1.00\text{ Hz}$,
it is already $-2.8\times 10^{-4}$ at $R = 100\text{ km}$ and
$-6\times 10^{-6}$ at $R = 25{,}000\text{ km}$.

\begin{table}[!htbp]
\centering
\caption{Exact concentric two-layer sphere spheroidal benchmark ($R=5000\text{ km}$,
$g=p=1/R$) versus the layered Rayleigh variational prediction
$a_\alpha(\omega)+a_\beta(\omega)$ from \eqref{eq:var-aa}--\eqref{eq:var-ab}
for the crustal model of Section~\ref{sec:2layer-demo} ($h=1\text{ km}$).
Residuals in the final column are computed from unrounded values prior to
formatting.}
\label{tab:2layer-sphere}
\begin{tabular}{ccccccc}
\toprule
$f$ (Hz) & $k_0 R$ & $a_\alpha$ (var.) & $a_\beta$ (var.) & $a_\alpha+a_\beta$ (var.) & Exact sphere & Residual \\
\midrule
$0.20$ & $2{,}102$  & $+1.8773$ & $-0.1479$ & $+1.7294$ & $+1.7285$ & $-0.0009$ \\
$0.41$ & $4{,}643$  & $+1.8555$ & $-0.1202$ & $+1.7352$ & $+1.7353$ & $0.0000$ \\
$0.62$ & $8{,}651$  & $+0.9618$ & $-0.3494$ & $+0.6124$ & $+0.6113$ & $-0.0011$ \\
$0.65$ & $9{,}819$  & $+0.6113$ & $-0.3758$ & $+0.2354$ & $+0.2346$ & $-0.0008$ \\
$0.67$ & $10{,}642$ & $+0.5042$ & $-0.3636$ & $+0.1406$ & $+0.1401$ & $-0.0005$ \\
$0.69$ & $11{,}460$ & $+0.4720$ & $-0.3409$ & $+0.1311$ & $+0.1307$ & $-0.0004$ \\
$1.00$ & $21{,}246$ & $+1.0750$ & $-0.1585$ & $+0.9166$ & $+0.9165$ & $0.0000$ \\
$1.45$ & $32{,}261$ & $+1.5616$ & $-0.1156$ & $+1.4460$ & $+1.4460$ & $0.0000$ \\
\bottomrule
\end{tabular}
\end{table}

Because a spherical benchmark tests only the isotropic sum
$a_\alpha + a_\beta$, we further validate $a_\alpha(\omega)$ and
$a_\beta(\omega)$ \emph{separately} on the same two-layer crustal model using
exact plane-strain circumferential ($g = 1/R,\, p = 0$) and axisymmetric axial
($g = 0,\, p = 1/R$) cylindrical P--SV eigenproblems. In both geometries, the
exact cylindrical displacement--traction fourth-order radial ODE is integrated
across the $h = 1\text{ km}$ outer shell (fourth-order Runge--Kutta, $200$
steps) from regular Bessel ($J_\nu$, circumferential) or modified-Bessel
($I_0, I_1$, axial) solid-core solutions at $r = R - h$ to the traction-free
boundary at $r = R$, yielding the exact effective finite-radius sensitivity
$-R\,[k_{\mathrm{cyl}}(\omega) - k_0(\omega)]$ at fixed $\omega$. Here the
axial problem admits continuous axial wavenumber $k$, while the
circumferential problem evaluates the local secular continuation with
continuous real Bessel order $\nu = k R$ at fixed $\omega$ (consistent with
Section~\ref{sec:three-geom}; independent discrete integer-order periodic
eigenmodes $k_n = n/R$ evaluated at their eigenfrequencies $f_n$ exhibit the
same $O(R^{-1})$ residuals). As reported
in Table~\ref{tab:2layer-cyl}, both individual channels converge cleanly as
$O(R^{-1})$ (residuals drop fivefold from $R = 1000\text{ km}$ to
$R = 5000\text{ km}$) to the variational predictions \eqref{eq:var-aa} and
\eqref{eq:var-ab}, confirming $a_\alpha$ to $3.4\times 10^{-4}$ and $a_\beta$
to $8.5\times 10^{-5}$ at $R = 5000\text{ km}$ deep inside the Airy-phase
trough ($f = 0.69\text{ Hz}$) and ruling out any hidden cancellation between the
two channels.

\begin{table}[!htbp]
\centering
\caption{Channel-by-channel validation of individual layered Rayleigh
variational coefficients $a_\alpha(\omega)$ and $a_\beta(\omega)$ from
\eqref{eq:var-aa}--\eqref{eq:var-ab} against exact two-layer circumferential
($g=1/R,\, p=0$) and axial ($g=0,\, p=1/R$) cylindrical P--SV modes for the
crustal model of Section~\ref{sec:2layer-demo} ($h=1\text{ km}$).}
\label{tab:2layer-cyl}
\resizebox{\linewidth}{!}{%
\begin{tabular}{cccccccc}
\toprule
$f$ (Hz) & $R$ (km) & $a_\alpha$ (cyl.) & $a_\alpha$ (var.) & Error & $a_\beta$ (cyl.) & $a_\beta$ (var.) & Error \\
\midrule
$0.20$ & $1000$ & $+1.8669$ & $+1.8773$ & $-1.04\times 10^{-2}$ & $-0.1465$ & $-0.1479$ & $+1.45\times 10^{-3}$ \\
$0.20$ & $5000$ & $+1.8752$ & $+1.8773$ & $-2.13\times 10^{-3}$ & $-0.1477$ & $-0.1479$ & $+2.87\times 10^{-4}$ \\
$0.69$ & $1000$ & $+0.4703$ & $+0.4720$ & $-1.69\times 10^{-3}$ & $-0.3405$ & $-0.3409$ & $+4.23\times 10^{-4}$ \\
$0.69$ & $5000$ & $+0.4717$ & $+0.4720$ & $-3.37\times 10^{-4}$ & $-0.3408$ & $-0.3409$ & $+8.54\times 10^{-5}$ \\
$1.00$ & $1000$ & $+1.0748$ & $+1.0750$ & $-2.39\times 10^{-4}$ & $-0.1583$ & $-0.1585$ & $+1.73\times 10^{-4}$ \\
$1.00$ & $5000$ & $+1.0750$ & $+1.0750$ & $-4.88\times 10^{-5}$ & $-0.1584$ & $-0.1585$ & $+3.37\times 10^{-5}$ \\
\bottomrule
\end{tabular}}
\end{table}

\section{Extension to Layered Love Waves: Elastodynamic Traction, Spherical Toroidal Validation, and WKB Diagnosis}
\label{sec:love}

\subsection{Closed-form elastodynamic Fredholm solvability condition}

In the principal-symmetry geometries considered here (spherical toroidal
oscillations and the pure axial torsional and circumferential anti-plane
cylinder families), SH-polarized Love waves decouple identically from P--SV
Rayleigh waves; on a general smooth 3-D curved surface, as noted in
Section~\ref{sec:kinematics}, sagittal reflection parity ensures that any
off-diagonal twist $\tau$ makes zero first-order contribution to the
\emph{diagonal} local modal eigenvalue of an isolated, nondegenerate Love
branch (whereas off-diagonal P--SV/SH mixing can still enter the wavefield at
first order or couple near-degenerate branches; see
Section~\ref{sec:limitations}). While WKB treatments of curved Love-type
layers have been explored previously \citep[e.g.,][]{Patnaik2020}, we derive
the first-order curvature sensitivities directly from the full curvilinear
elastodynamic shear-traction condition. Consider SH-polarized Love waves
($u_\beta = V(\gamma)e^{ik\alpha}$) trapped in a low-velocity layer of thickness $h$ ($\beta_1, \mu_1$) over a faster
half-space ($\beta_2 > \beta_1, \mu_2$). The flat-surface dispersion relation
is $\tan(\xi_1 h) = (\mu_2\xi_2)/(\mu_1\xi_1)$, with
$\xi_1 = \sqrt{\omega^2/\beta_1^2 - k^2}$,
$\xi_2 = \sqrt{k^2 - \omega^2/\beta_2^2}$, and eigenfunction
$V_0(\gamma)=\cos(\xi_1\gamma)$ for $0\le\gamma\le h$ and
$V_0(\gamma)=\cos(\xi_1 h)e^{-\xi_2(\gamma-h)}$ for $\gamma\ge h$.

To first order in curvature ($m=g+p$), the bulk curved-surface SH depth ODE is
\begin{equation}\label{eq:love-ode}
V'' - m\,V' + (\xi_1^2 - 2gk^2\gamma)\,V = 0\;\;\text{(layer)},
\qquad
V'' - m\,V' - (\xi_2^2 + 2gk^2\gamma)\,V = 0\;\;\text{(substrate)}.
\end{equation}
(For a smoothly varying shear-modulus profile $\mu(\gamma)$, the general
divergence form is $(\mu V')' - m\mu V' + p\mu' V + [\rho\omega^2 - \mu k^2(1+2g\gamma)]V = 0$; integrating the additional $+p\mu' V$ term by parts yields the exact same solvability conditions below.)
Crucially, because the SH displacement $u_\beta$ points along the transverse
$\beta$-coordinate curve (with exact metric factor $h_\beta = 1 - p\gamma$
along principal directions), the curvilinear shear traction
$\sigma_{\gamma\beta} = \mu[\partial_\gamma u_\beta + p u_\beta/(1 - p\gamma)]$
contains, to first order in $p$ (and exactly at the free surface $\gamma=0$),
the Christoffel curvature coupling term $+p\mu u_\beta$:
\begin{equation}\label{eq:love-traction}
\sigma_{\gamma\beta} = \mu\!\left(\frac{\partial u_\beta}{\partial \gamma} + p\,u_\beta\right) + O(p^2).
\end{equation}
Enforcing $\sigma_{\gamma\beta}(0) = 0$ at the free surface and continuity of
$\sigma_{\gamma\beta}$ across every internal interface $\gamma = h_j$ yields
the first-order boundary and jump conditions
\begin{equation}\label{eq:love-bc}
\mu_1 V_1'(0) = -p\,\mu_1 V_0(0),
\qquad
\bigl[\mu V_1'\bigr]_{h_j^-}^{h_j^+} = -p\,\bigl[\mu\bigr]_{h_j^-}^{h_j^+} V_0(h_j).
\end{equation}
Perturbing $V = V_0 + V_1$ and $k = k_0 + D_1 g + D_2 p$ and integrating by
parts under the shear-modulus weighted inner product
$\lag f, g\rag = \int_0^\infty \mu(\gamma)\,f(\gamma)\,g(\gamma)\,\dd\gamma$,
the boundary and interface terms \eqref{eq:love-bc} contribute an additional
$-2p\lag V_0', V_0\rag$ to the $p$-channel (while leaving the $g$-channel
unchanged). This yields the exact elastodynamic Fredholm coefficients:
\begin{equation}\label{eq:love-d1d2}
D_1 = -\frac{\lag V_0', V_0\rag + 2k_0^2\lag\gamma V_0, V_0\rag}{2k_0\lag V_0, V_0\rag},
\qquad
D_2 = -\frac{3\lag V_0', V_0\rag}{2k_0\lag V_0, V_0\rag},
\end{equation}
with the corresponding phase-velocity sensitivities $a_\alpha = -D_1$ and
$a_\beta = -D_2$ satisfying the exact geometric identity
\begin{equation}\label{eq:love-diff}
D_1 - \tfrac{1}{3} D_2 = -\frac{k_0\lag\gamma V_0, V_0\rag}{\lag V_0, V_0\rag} = -k_0\,\bar\gamma,
\end{equation}
where $\bar\gamma$ is the shear-energy-weighted centroid depth. Importantly,
\eqref{eq:love-d1d2}--\eqref{eq:love-diff} hold for \emph{arbitrary} $N$-layer
or continuous 1-D shear-modulus profiles $\mu(\gamma)$; for
piecewise-constant $N$-layer models, internal interface jumps are captured
directly by
$\lag V_0',V_0\rag = \tfrac{1}{2}\sum_j(\mu_j-\mu_{j+1})V_0(h_j)^2 - \tfrac{1}{2}\mu_1 V_0(0)^2$
(continuous profiles include the additional
$-\tfrac{1}{2}\int_0^\infty \mu'(\gamma)V_0(\gamma)^2\,\dd\gamma$ term, or
simply evaluate $\int_0^\infty \mu V_0' V_0\,\dd\gamma$ directly).
Omitting the $+p\mu V$ traction term in \eqref{eq:love-traction} (i.e.,
imposing scalar-acoustic Neumann boundary conditions $V'(0)=0$ and
$[\mu V']=0$) drops the factor of $3$ in $D_2$, underestimating the true
transverse Love-wave curvature sensitivity by a factor of $3$. For the
single-layer model, all three inner products evaluate in closed form:
\begin{align}
\lag V_0, V_0\rag &= \mu_1\!\left[\frac{h}{2} + \frac{\sin(2\xi_1 h)}{4\xi_1}\right] + \frac{\mu_2\cos^2(\xi_1 h)}{2\xi_2},\\
\lag V_0', V_0\rag &= \tfrac{1}{2}\Bigl[(\mu_1-\mu_2)\cos^2(\xi_1 h) - \mu_1\Bigr],\\
\lag\gamma V_0, V_0\rag &= \mu_1\!\left[\frac{h^2}{4} + \frac{h\sin(2\xi_1 h)}{4\xi_1} + \frac{\cos(2\xi_1 h)-1}{8\xi_1^2}\right] + \mu_2\cos^2(\xi_1 h)\!\left[\frac{1}{4\xi_2^2} + \frac{h}{2\xi_2}\right].
\end{align}

\subsection{Canonical elastodynamic benchmarks and WKB diagnosis}

\begin{figure}[!htbp]
\centering
\includegraphics[width=0.96\linewidth]{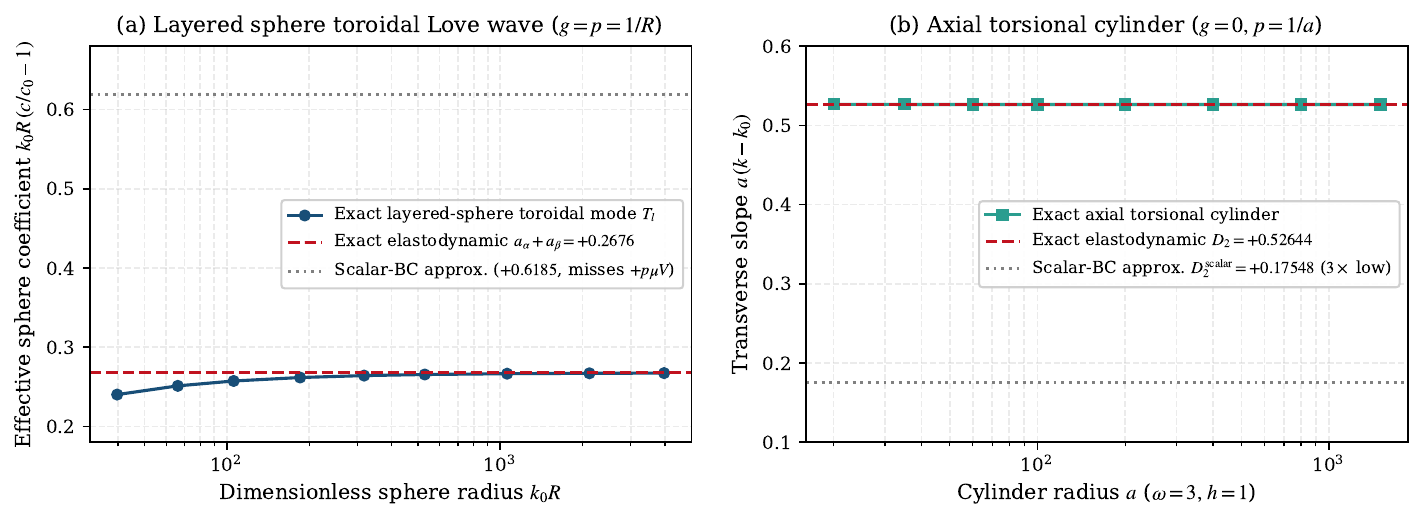}
\caption{Exact elastodynamic validation of layered Love-wave curvature
coefficients ($\beta_1=1$, $\beta_2=2$, $\mu_1=1$, $\mu_2=4$, $h=1$,
$\omega=3$). (a) Exact concentric two-layer sphere toroidal modes $T_l$
($g=p=1/R$) converging as $O((k_0 R)^{-1})$ to the elastodynamic sum
$a_\alpha + a_\beta = +0.2676$, ruling out the scalar-BC prediction
($+0.6185$). (b) Exact axial torsional cylinder modes ($g=0,\, p=1/a$)
converging to $D_2 = +0.52644$, confirming the factor-of-$3$ elastodynamic
traction correction.}
\label{fig:love-sphere}
\end{figure}

We validate \eqref{eq:love-d1d2} on the canonical layered Love model
$\beta_1=1$, $\beta_2=2$, $\mu_1=1$, $\mu_2=4$, $h=1$, $\omega=3$
($k_0=2.647703172$, $c_0=1.133058$) across three exact constant-curvature
elastodynamic geometries, the first-order Airy-function ODE solution, and two
defective comparison approximations
(Table~\ref{tab:love} and Fig.~\ref{fig:love-sphere}):
(1) exact circumferential cylinder SH Bessel secular equation ($u_z$, where
$p=0$ so $\sigma_{rz}=\mu\partial_r u_z$, isolating $D_1$);
(2) exact axial torsional cylinder modes ($u_\theta(r)e^{ikz}$, where
$g=0, p=1/a$ and $\sigma_{r\theta}=\mu(u_\theta'-u_\theta/r)$, isolating $D_2$);
(3) exact concentric two-layer sphere toroidal free oscillations $T_l$
\citep{Dahlen1998}, integrating the exact radial toroidal ODE system
$W'=W/r+T/\mu_1$, $T'=-3T/r+[\mu_1(L-2)/r^2-\rho_1\omega^2]W$ across the
outer shell $r\in[R-h, R]$ and matching to the exact solid-core admittance
$T_2/W_2 = \mu_2[(l-1)/R_1 - k_2 j_{l+1}(k_2 R_1)/j_l(k_2 R_1)]$ at
$R_1=R-h$ (isolating $D_1 + D_2$);
(4) our analytic first-order elastodynamic Fredholm formulas \eqref{eq:love-d1d2};
(5) Airy-function solution of the transformed first-order circumferential ODE
$W''+(\xi_1^2-2gk^2\gamma)W=0$ (with $V=e^{g\gamma/2}W$); and
(6) the erroneous scalar-BC approximation ($D_2^{\mathrm{scalar}} = D_2/3$)
and naive phase-integral WKB.

\begin{table}[!htbp]
\centering
\caption{Canonical elastodynamic benchmarks and comparison approximations for
layered Love-wave curvature coefficients ($\beta_1=1$, $\beta_2=2$, $\mu_1=1$,
$\mu_2=4$, $h=1$, $\omega=3$).}
\label{tab:love}
\resizebox{\linewidth}{!}{%
\begin{tabular}{lcccc}
\toprule
Method & $D_1$ & $D_2$ & $D_1 + D_2$ & Status / finite-$R$ residual \\
\midrule
Exact circ.\ cylinder SH Bessel ($a=2000$) & $-0.7939140$ & --- & --- & $g$-channel ref.\ (diff.\ $8.2\times 10^{-5}$) \\
Exact axial torsional cylinder ($a=2000$) & --- & $+0.5264426$ & --- & $p$-channel ref.\ (diff.\ $2.0\times 10^{-6}$) \\
Exact layered-sphere toroidal $T_l$ ($R=2000$) & --- & --- & $-0.267337$ & sphere ref.\ (diff.\ $2.2\times 10^{-4}\to 0$) \\
\textbf{Closed-form elastodynamic Fredholm \eqref{eq:love-d1d2}} & $-0.7939958$ & $+0.5264406$ & $-0.267555$ & analytic first-order \\
Airy-function solution (first-order ODE) & $-0.7939953$ & --- & --- & rel.\ diff.\ $6\times 10^{-7}$ \\
Scalar-Neumann BC approx.\ (omits $+p\mu V$) & $-0.7939958$ & $+0.1754802$ & $-0.618516$ & $D_2$ low by $3\times$ \\
Naive phase-integral WKB & $-1.4924$ & --- & --- & $88\%$ error (fails) \\
\bottomrule
\end{tabular}}
\end{table}

All three constant-curvature elastodynamic benchmarks converge consistently
with $O(R^{-1})$ to the analytic Fredholm coefficients
$a_\alpha = +0.7940$, $a_\beta = -0.5264$, and $a_\alpha + a_\beta = +0.2676$:
at radius $a = R = 2000$, the circumferential SH cylinder residual (evaluated
via continuous real order $\nu = ka$ at fixed $\omega$) is
$8.17\times 10^{-5}$ (shrinking to $3.27\times 10^{-5}$ at $a = 5000$ and
$1.62\times 10^{-5}$ at $a = 10{,}000$), the axial torsional cylinder residual
is $2.0\times 10^{-6}$ (relative $3.8\times 10^{-6}$), and the layered-sphere
toroidal residual is $2.18\times 10^{-4}$ (relative $8.15\times 10^{-4}$,
shrinking to $4.1\times 10^{-5}$ at $R = 10{,}000$). Because the SH
eigenfunction in these symmetric channels remains purely horizontal, there is
no cross-polarization P--SV/SH coupling (while the curvilinear SH basis
connection itself generates the $+p\mu u_\beta$ shear-traction term). As shown in
Fig.~\ref{fig:love-sphere}a--b, both the exact layered-sphere toroidal modes (cf.\ spherical multilayered
elastodynamic modeling in \citet{Hu2024SRL}) and the exact axial torsional
cylinder converge cleanly to the
elastodynamic predictions and definitively rule out the scalar-Neumann BC
approximation. Meanwhile, naive phase-integral WKB misses $D_1$ by $88\%$
($-1.4924$) due to three compounding errors: (i) neglecting the transformed
free-surface condition $W'(0) = -(g/2)W(0)$ ($\sim 21\%$ of the error),
(ii) the large-argument asymptotic of $\mathrm{Ai}(-z)$ carrying a
non-vanishing phase bias as $g\to 0$ ($\sim 67\%$), and (iii) omitting the
WKB amplitude prefactor at the layer interface. Replacing the phase integral
with exact Airy functions ($\mathrm{Ai}, \mathrm{Bi}$) restores agreement to
$4.4\times 10^{-7}$.

Table~\ref{tab:r-vs-l} synthesizes the key geometric and elastodynamic contrasts between homogeneous Rayleigh-wave and layered Love-wave curvature sensitivities.

\begin{table}[!htbp]
\centering
\caption{Comparison of Rayleigh-wave ($\nu=0.25$ homogeneous) and Love-wave
(canonical layered elastodynamic model) curvature properties.}
\label{tab:r-vs-l}
\resizebox{\linewidth}{!}{%
\begin{tabular}{lcc}
\toprule
Property & Rayleigh ($\nu=0.25$) & Love (test model) \\
\midrule
$a_\alpha = -D_1$ (along-propagation) & $+1.9139$ & $+0.7940$ \\
$a_\beta = -D_2$ (transverse) & $-0.1343$ & $-0.5264$ \\
Anisotropy ratio $|a_\alpha/a_\beta|$ & $14.2$ & $1.51$ \\
Sphere combination $a_\alpha+a_\beta$ & $+1.7796$ & $+0.2676$ \\
Basis / frame connection & P--SV rotation/connection & SH basis connection; no P--SV coupling in symmetric channels \\
Channel decoupling & coupled (or unified variational) & decoupled in diagonal eigenvalue \\
\bottomrule
\end{tabular}}
\end{table}

\section{Applicability Regimes, Limitations, and Practical Implications}
\label{sec:seismo}

\subsection{Illustrative correction magnitude and observational significance}

\begin{figure}[!htbp]
\centering
\includegraphics[width=0.90\linewidth]{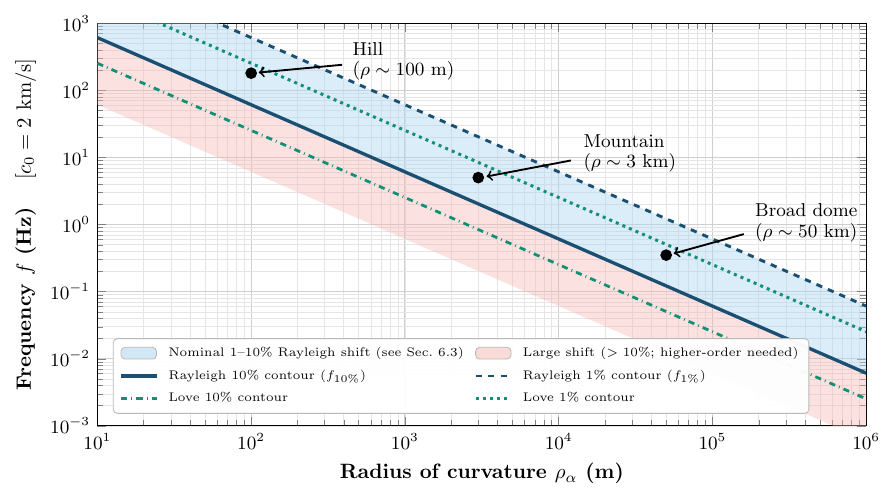}
\caption{Illustrative local curvature-shift magnitude contours in
$(\rho_\alpha, f)$ space for nominal $c_0=2\text{ km/s}$. The shaded blue
band marks a nominal $1\% \le |\delta c/c_0| \le 10\%$ single-channel local
shift for homogeneous Rayleigh waves ($|a_\alpha|=1.914$); green
dash-dotted/dotted lines show the corresponding contours for the canonical
Love-wave coefficient ($|a_\alpha|=0.794$). Below the $10\%$ contour, the red
shading marks nominal $10\%\text{--}100\%$ linear Rayleigh predictions where
higher-order analysis is required (below the lower edge of the red band, the
linear prediction exceeds $100\%$ and is not physically interpretable). These
contours illustrate local magnitude only and do
not replace the separate tangential slow-variation, penetration-depth, and
modal-isolation assumptions of Section~\ref{sec:limitations}.}
\label{fig:regime}
\end{figure}

For a single dominant curvature channel with locally constant $c_0$ and
$a_\alpha$, the nominal first-order local phase-velocity shift magnitude
\begin{equation}\label{eq:shift-mag}
\left|\frac{\delta c}{c_0}\right| \approx \frac{|a_\alpha|}{k_0\rho_\alpha}
= \frac{|a_\alpha|\,c_0}{2\pi f\,\rho_\alpha}
\end{equation}
is \emph{inversely} proportional to frequency $f$. To illustrate typical
order-of-magnitude scales, two nominal reference contours can be drawn in
$(\rho_\alpha, f)$ space:
\begin{itemize}
  \item \textbf{$10\%$ local-shift contour ($|\delta c/c_0| = 10\%$):}
  \begin{equation}\label{eq:fmin}
  f_{10\%} = \frac{10\,|a_\alpha|\,c_0}{2\pi\,\rho_\alpha}.
  \end{equation}
  Below $f_{10\%}$ (i.e.\ $k_0\rho_\alpha < 10|a_\alpha|$), the predicted
  first-order shift exceeds $10\%$ and higher-order curvature terms or
  full-wave analysis are required.
  \item \textbf{$1\%$ local-shift contour ($|\delta c/c_0| = 1\%$):}
  \begin{equation}\label{eq:fmax}
  f_{1\%} = \frac{100\,|a_\alpha|\,c_0}{2\pi\,\rho_\alpha}
  \quad\Longleftrightarrow\quad
  \lambda = \frac{2\pi\,\rho_\alpha}{100\,|a_\alpha|}.
  \end{equation}
  Above $f_{1\%}$, the \emph{local} single-channel velocity perturbation falls
  below $1\%$ (though smaller local shifts can still accumulate measurably over
  long propagation paths or remain undetectable over short paths depending on
  data noise).
\end{itemize}
For fixed $(c_0, a_\alpha)$, the nominal $1\%\text{--}10\%$ magnitude band
spans one decade in frequency, $f_{10\%} \le f \le f_{1\%}$
(Fig.~\ref{fig:regime} and Table~\ref{tab:window}). Because the dimensionless
scaling $10|a_\alpha| \le k_0\rho_\alpha \le 100|a_\alpha|$ is scale-invariant,
the same nominal magnitude band maps directly to ultrasonic nondestructive
testing: for steel or aluminum components ($c_0 \approx 3\text{ km/s}$) with
millimeter-to-centimeter curvature radii ($\rho_\alpha = 5\text{--}50\text{ mm}$),
nominal $1\%\text{--}10\%$ local shifts fall over $f \approx 0.2\text{--}20\text{ MHz}$.
Two caveats are essential: (i) in dispersive layered media where $c_0(\omega)$,
$a_\alpha(\omega)$, and $a_\beta(\omega)$ vary strongly with frequency, these
magnitude inequalities must be evaluated implicitly across both curvature
channels rather than via constant-coefficient power laws; and (ii) a nominal
$1\%\text{--}10\%$ local shift is \emph{not} by itself a sufficient validity
criterion for curved-surface propagation---independent weak-curvature,
tangential slow-variation, and modal-isolation conditions must also hold
(Section~\ref{sec:limitations}). Note also that in a classical slow layer over
a fast half-space ($\beta_1 < \beta_2$), the fundamental Love mode $L_0$ is
trapped for all $k_0 h > 0$ (higher Love modes have frequency-dependent
cutoffs).

\begin{table}[!htbp]
\centering
\caption{Illustrative nominal frequency band $[f_{10\%},\; f_{1\%}]$ (Hz)
corresponding to a $1\%\text{--}10\%$ single-channel local shift for nominal
$c_0 = 2\text{ km/s}$ (subject to the separate validity assumptions of
Section~\ref{sec:limitations}).}
\label{tab:window}
\begin{tabular}{lccc}
\toprule
Topographic scale & $\rho_\alpha$ (m) & Rayleigh ($|a_\alpha|=1.914$) & Love ($|a_\alpha|=0.794$) \\
\midrule
Broad dome / plateau & $50{,}000$ & $0.12\text{--}1.2\text{ Hz}$ & $0.05\text{--}0.51\text{ Hz}$ \\
Mountain flank & $3{,}000$ & $2.0\text{--}20\text{ Hz}$ & $0.84\text{--}8.4\text{ Hz}$ \\
Broad hill & $1{,}000$ & $6.1\text{--}61\text{ Hz}$ & $2.5\text{--}25\text{ Hz}$ \\
Sharp hill & $100$ & $61\text{--}610\text{ Hz}$ & $25\text{--}250\text{ Hz}$ \\
\bottomrule
\end{tabular}
\end{table}

\subsection{Path lengthening \texorpdfstring{vs.\ }{vs. }curvature-induced phase delay}

For a topographic feature of height $h_{\mathrm{top}}$ and half-width
$w_{\mathrm{top}}$ (characteristic curvature radius
$\rho_\alpha \sim w_{\mathrm{top}}^2/h_{\mathrm{top}}$), the local geometric
excess path-length phase delay
$\Delta t_{\text{path}} \sim h_{\mathrm{top}}^2/(2 w_{\mathrm{top}} c_0)$
and the single-channel local curvature phase delay
$\Delta t_{\text{curv}} \sim (|a_\alpha| h_{\mathrm{top}})/(k_0 w_{\mathrm{top}} c_0)$
have the local order-of-magnitude ratio
\begin{equation}\label{eq:path-curv}
\frac{\Delta t_{\text{curv}}}{\Delta t_{\text{path}}}
\sim \frac{2\,|a_\alpha|}{k_0 h_{\mathrm{top}}} = \frac{2\,|a_\alpha|}{\Pi},
\qquad \Pi \equiv k_0 h_{\mathrm{top}} = \frac{2\pi h_{\mathrm{top}}}{\lambda}.
\end{equation}
Two important physical qualifications apply beyond this local scaling:
\begin{enumerate}
  \item \textbf{Integrated cancellation on symmetric features:} Along a ray
  path $s$, the accumulated first-order curvature phase delay is
  $-(1/\omega)\int (a_\alpha g + a_\beta p)\,\dd s$. Across a complete
  symmetric 3-D Gaussian hill
  $h(x,y) = h_{\mathrm{top}}\exp[-(x^2+y^2)/(2w_{\mathrm{top}}^2)]$ along the
  centerline $y=0$, small-slope curvatures satisfy $g \approx -h_{xx}$ and
  $p \approx -h_{yy}$, so the along-track integral $\int_{-\infty}^{\infty} g\,\dd x = 0$
  cancels identically when endpoint slopes vanish, whereas the transverse
  integral $\int_{-\infty}^{\infty} p\,\dd x = \sqrt{2\pi}\,h_{\mathrm{top}}/w_{\mathrm{top}}$
  does not; thus the net integrated curvature phase delay across a full
  symmetric hill is controlled by $a_\beta$ rather than $a_\alpha$ (partial
  crossings, ridges, or bent rays alter this cancellation).
  \item \textbf{Phase delay vs.\ group delay:} In a homogeneous half-space
  where $c_0$, $a_\alpha$, and $a_\beta$ are frequency-independent,
  $\delta k = -(a_\alpha g + a_\beta p)$ is independent of $\omega$; hence
  along a fixed ray path it produces a dispersive \emph{phase delay}
  $\delta\phi/\omega \propto 1/\omega$ but \emph{zero} first-order group delay
  ($\partial\delta k/\partial\omega = 0$). In layered media, both the
  frequency dependence of $a_\alpha(\omega), a_\beta(\omega)$ and curved-ray
  path effects can contribute to both phase and group delays, and geometric
  path extension produces a frequency-independent path length (whose travel-time
  delay scales with $1/c_0(\omega)$ or $1/U_g(\omega)$).
\end{enumerate}
Because Rayleigh and Love waves exhibit markedly different local curvature
sensitivities (Table~\ref{tab:r-vs-l}) and multicomponent ambient-noise
methods now routinely extract fundamental- and higher-mode Rayleigh and Love
dispersion curves simultaneously \citep{Hu2020JGR_FJ}, uncorrected
topographic curvature in steep orogenic belts such as the eastern Himalayan
syntaxis and southeastern Tibetan Plateau \citep{Hu2020JGR_EHS,Hu2025EPSL}
could potentially bias upper-crustal shear-wave velocity and radial-anisotropy
inversions, depending on path geometry, sensitivity kernels, data coverage,
and regularization---a question to be quantified in a companion geophysical
study.

\subsection{Theoretical limitations and validity assumptions}
\label{sec:limitations}

Four distinct asymptotic conditions delineate the domain of validity of the
first-order local modal framework developed here:
\begin{enumerate}
  \item \textbf{Weak local curvature over modal penetration depth:}
  Both principal curvatures must remain small relative to the modal
  localization depth $d_{\mathrm{eff}}$, i.e.,
  $\mu_{\mathrm{geom}} = \max(|\kappa_1|,|\kappa_2|)\,d_{\mathrm{eff}} \ll 1$,
  so that the normal coordinate map remains nonsingular across the significant
  eigenfunction support and each individual first-order term remains small
  (not merely a cancelling sum). While $k_0\rho \gg 1$ is the standard proxy
  for tightly localized homogeneous modes, a long substrate tail in a layered
  Love mode or a near-cutoff overtone can make $d_{\mathrm{eff}} \gg k_0^{-1}$.
  Near tightly curved ridges, machined corners, or cavities, higher-order
  $O((k_0\rho)^{-2})$ corrections, diffraction, and mode conversion become
  significant.
  \item \textbf{Slow tangential variation and isolated modal branch:}
  Applying the locally frozen dispersion law along a spatially varying curved
  surface independently requires tangential scale separation,
  $\varepsilon_{\mathrm{slow}} = (k_0 L_\kappa)^{-1} \ll 1$, where $L_\kappa$
  is a characteristic horizontal length scale of curvature variation in both
  propagation and transverse directions (avoiding singular local ratios such
  as $|\nabla_\perp\kappa|/(k_0|\kappa|)$ at curvature zero-crossings). In
  addition, the variational and Fredholm derivations assume a simple, isolated
  trapped modal branch with finite nonzero group velocity $U_g(\omega)$ and
  sufficient separation from neighboring modes and the bulk continuum; near
  mode crossings or degeneracies, off-diagonal twist ($\tau$) and lateral
  coupling require coupled-mode perturbation or full-wave modeling.
  \item \textbf{Normal-conformal subsurface stratification and radiation leakage:}
  The layered integrals in Sections~\ref{sec:layered-rayleigh}
  and~\ref{sec:love} assume that material properties depend solely on the
  inward normal depth coordinate $\gamma$ (locally parallel, normal-conformal
  layering); dipping internal velocity discontinuities introduce additional
  lateral-heterogeneity coupling terms. Moreover, our first-order perturbation
  captures only the real-valued local phase-velocity shift, omitting
  exponentially small (creeping-wave) or higher-order bulk-wave radiation
  attenuation on strongly curved boundaries.
  \item \textbf{Local modal eigenvalue vs.\ finite-frequency displacement measurements:}
  The first-order coefficients derived here describe the local eigenvalue
  perturbation for an isolated surface-wave branch in a locally frozen
  normal-coordinate model. They are \emph{not}, by themselves, the phase
  perturbation of an arbitrary finite-frequency displacement measurement
  excited by a point source or ambient-noise cross-correlation. Even when
  local curvature is weak ($k_0\rho \gg 1$), topographic variation on a
  wavelength scale ($k_0 L_\kappa \sim O(1)$) can strongly alter the measured
  component phase---including its sign---through eigenfunction-profile
  distortion, interference with nonmodal and neighboring modal components,
  diffraction/scattering, and the specific measurement operator. In that
  wavelength-scale regime, full-wavefield finite-frequency shape derivatives
  or numerical wavefield modeling are required, whereas the present framework
  provides the exact asymptotic local modal limit.
\end{enumerate}

\section{Conclusions}
\label{sec:conclusions}

We have established a unified, analytically benchmarked first-order local
modal curvature perturbation framework for Rayleigh and Love surface waves on
smooth curved boundaries:
\begin{enumerate}
  \item For homogeneous Rayleigh waves, exact three-geometry constant-curvature
  benchmarks (homogeneous sphere spheroidal modes, circumferential cylinder,
  and axial Pochhammer--Chree cylinder; cf.\ \citet{Kirpichnikova2010})
  independently confirm the asymptotic coefficients
  $a_\alpha=+1.91390459$, $a_\beta=-0.13432124$, and
  $a_\alpha+a_\beta=+1.77958335$ at $\nu=0.25$, matching \citet{Babich1962}
  and \citet{Gregory1971} to better than $10^{-10}$. Four later treatments
  \citep{Biryukov1995,Babich2004,Jin2005,Zhang2020} contain identifiable
  truncation, algebraic, or typographical discrepancies that degrade $a_\beta$
  by $2.5\times$--$8.5\times$ or reverse the sign on a convex sphere.
  \item Recasting the local two-curvature angular dependence
  \citep{Biryukov1995,Krylov2019} via Euler's formula in the tangent plane
  yields a compact $2\psi$ apparent azimuthal anisotropy law separating
  mean-curvature isotropic shifts ($\propto a_\alpha+a_\beta$) from
  deviatoric-curvature $2\psi$ anisotropy ($\propto a_\alpha-a_\beta$),
  extended here to dispersive layered coefficients $a_\alpha(\omega), a_\beta(\omega)$.
  \item Extending the theory to vertically heterogeneous (locally conformal)
  Rayleigh waves via a stationary Hamilton--Rayleigh variational integral
  yields exact, material-derivative-free formulas for $a_\alpha(\omega)$ and
  $a_\beta(\omega)$ of isolated trapped modes that recover homogeneous limits
  to 12 digits. On a two-layer crustal model, Airy-phase dispersion reduces
  $a_\alpha$ by $75\%$ and amplifies $|a_\beta|$ by $2.8\times$---confirmed
  independently both in combination by exact concentric two-layer sphere
  spheroidal modes ($\le 0.0011$ at $R=5000\text{ km}$, reaching
  $-7.0\times 10^{-5}$ at $0.69\text{ Hz}$ and $-6\times 10^{-6}$ at
  $1.00\text{ Hz}$ for $R=25{,}000\text{ km}$, vs.\ $-1.8\times 10^{-4}$ at
  $0.20\text{ Hz}$) and separately channel-by-channel by exact two-layer
  circumferential and axial cylindrical modes ($\le 3.4\times 10^{-4}$ in
  $a_\alpha$ and $\le 8.5\times 10^{-5}$ in $a_\beta$ at $0.69\text{ Hz}$,
  $R=5000\text{ km}$).
  \item For layered SH Love waves, exact concentric layered-sphere toroidal
  oscillations ($T_l$), axial torsional cylinder modes, and circumferential
  SH cylinder modes converge as $O(R^{-1})$ to our closed-form elastodynamic
  Fredholm solvability formulas ($a_\alpha = +0.7940$, $a_\beta = -0.5264$,
  $a_\alpha+a_\beta = +0.2676$; finite-$R$ residuals $2.2\times 10^{-4}$ on
  the $R=2000$ sphere and $2.0\times 10^{-6}$ on the $a=2000$ axial cylinder),
  confirm a factor-of-$3$ transverse shear-traction amplification missed by
  scalar-Neumann boundary conditions, and diagnose the $88\%$ error of naive
  phase-integral WKB via the Airy-function solution of the first-order ODE.
  \item Illustrative $1\%\text{--}10\%$ single-channel local shift contours
  ($f_{10\%} \le f \le f_{1\%}$) identify nominal geophysical and ultrasonic
  scales where first-order curvature shifts are non-negligible, while
  quantitative curved-surface propagation independently requires weak local
  curvature over modal depth ($\max(|\kappa_1|,|\kappa_2|)d_{\mathrm{eff}} \ll 1$),
  tangential slow variation ($k_0 L_\kappa \gg 1$), modal isolation, and
  careful separation of local modal phase from finite-frequency displacement
  measurements.
\end{enumerate}

\section*{CRediT authorship contribution statement}
\textbf{Xiaohuan Jiang:} Methodology, Formal analysis, Validation, Writing --
original draft, Writing -- review \& editing.
\textbf{Shaoqian Hu:} Conceptualization, Methodology, Formal analysis, Software,
Validation, Visualization, Writing -- original draft, Writing -- review \&
editing, Supervision.

\section*{Declaration of competing interest}
The authors declare that there are no known competing financial interests or
personal relationships that could have appeared to influence the work reported
in this paper.

\section*{Data availability}
No new experimental or field datasets were generated in this study. All
analytical benchmark evaluations, variational integral computations, and
numerical verification scripts are reproducible directly from the equations
and model parameters reported in the manuscript and are available from the
corresponding author upon reasonable request.

\appendix

\section{Finite-\texorpdfstring{$X$}{X} Convergence of Exact Bessel \texorpdfstring{$D_2$}{D2}}
\label{app:d2conv}

Table~\ref{tab:d2conv} lists the exact axial cylinder sensitivity
$d_2(X) = [k(X) - c_S/c_R]\,X$ (where $k(X) = k/k_S$ is the dimensionless
axial wavenumber) as a function of dimensionless radius
$X = k_S a$ ($\nu=0.25$), confirming $O(X^{-1})$ convergence to
$D_{2,\infty} = +0.134321$. Residuals in the final column are computed from
the unrounded roots prior to formatting.

\begin{table}[!htbp]
\centering
\caption{Convergence of exact axial Bessel sensitivity $d_2(X)$ toward
$D_{2,\infty}=+0.134321$ ($\nu=0.25$).}
\label{tab:d2conv}
\begin{tabular}{ccc}
\toprule
$X = k_S a$ & $d_2(X)$ & $|d_2(X) - D_{2,\infty}|$ \\
\midrule
$50$   & $0.1229$ & $1.14\times 10^{-2}$ \\
$100$  & $0.1288$ & $5.52\times 10^{-3}$ \\
$200$  & $0.1316$ & $2.72\times 10^{-3}$ \\
$400$  & $0.1330$ & $1.35\times 10^{-3}$ \\
$800$  & $0.1337$ & $6.71\times 10^{-4}$ \\
$1600$ & $0.1340$ & $3.35\times 10^{-4}$ \\
$3200$ & $0.1342$ & $1.67\times 10^{-4}$ \\
\bottomrule
\end{tabular}
\end{table}

\section{Mixed-Curvature Additivity Verification}
\label{app:mixed}

Table~\ref{tab:mixed} verifies linear additivity $k_{\text{root}} = k_0 + D_1 g + D_2 p + O(g^2,p^2)$
under simultaneous along-propagation and transverse curvatures.

\begin{table}[!htbp]
\centering
\caption{Mixed-curvature additivity verification ($g=10^{-(j+1)}$,
$p=7\times 10^{-(j+2)}$, $j=1,\dots,4$, $\nu=0.25$; $k_0=1.087664$,
$D_1=-1.913905$, $D_2=+0.134321$).}
\label{tab:mixed}
\begin{tabular}{ccccc}
\toprule
$g$ & $p$ & $k_{\text{root}}$ & $k_0 + D_1 g + D_2 p$ & $|k_{\text{root}} - k_{\text{lin}}|$ \\
\midrule
$10^{-2}$ & $7\times 10^{-3}$ & $1.064313$ & $1.069465$ & $5.2\times 10^{-3}$ \\
$10^{-3}$ & $7\times 10^{-4}$ & $1.085812$ & $1.085844$ & $3.2\times 10^{-5}$ \\
$10^{-4}$ & $7\times 10^{-5}$ & $1.087482$ & $1.087482$ & $3.1\times 10^{-7}$ \\
$10^{-5}$ & $7\times 10^{-6}$ & $1.087646$ & $1.087646$ & $3.1\times 10^{-9}$ \\
\bottomrule
\end{tabular}
\end{table}

\section{Explicit Audited Literature Formulas for Homogeneous Rayleigh Waves}
\label{app:lit-formulas}

To make the literature audit in Section~\ref{sec:lit-audit} fully
self-contained and reproducible, we summarize the dimensionless building
blocks of the exact \citet{Babich1962} / \citet{Gregory1971} formulation and
the exact algebraic deviations of later treatments. Let
$\eta = v_s/v_p = \sqrt{(1-2\nu)/(2-2\nu)}$, $\xi_0 = c_R/v_s$,
$s_p = \sqrt{1 - \eta^2\xi_0^2}$, and $s_s = \sqrt{1 - \xi_0^2}$,
satisfying the planar Rayleigh secular equation
$(2 - \xi_0^2)^2 = 4 s_p s_s$. Defining the flat-surface secular denominators consistent with
\eqref{eq:A1G1B0}--\eqref{eq:ABC},
\begin{equation}\label{eq:app-D0}
B_0 = 4(2 - \xi_0^2) - 4 s_p s_s\!\left(\frac{1}{2 s_s^2} + \frac{1}{2 s_p^2} + 1\right),
\qquad
C_0 = 2(3 c_R^2 - 5 c_S^2),
\end{equation}
the exact first-order phase-velocity coefficients $a_\alpha$ and $a_\beta$
are given by the transport-equation ratios
\begin{equation}\label{eq:app-ab}
a_\alpha = -D_1 = \frac{A}{-2 C_0}, \qquad
a_\beta = -D_2 = \frac{B}{-2 C_0},
\end{equation}
where $C_0 = -5.8301\,c_R^2$, $A = +22.3166\,c_R^2$, and
$B = -1.5662\,c_R^2$ at $\nu = 0.25$ (yielding $a_\alpha = +1.91390459$ and
$a_\beta = -0.13432124$). For full reproducibility of Table~\ref{tab:audit} and
Figs.~\ref{fig:three-geom}--\ref{fig:poisson}, the explicit published
expressions evaluated in our audit are recorded below using each source's
original notation (reproduced directly from the published equations):
\begin{itemize}
  \item \textbf{\citet{Biryukov1995} (Eqs.~9.2.11--9.2.13):}
  With $q_0 = \sqrt{k_0^2 - k_l^2}$, $s_0 = \sqrt{k_0^2 - k_t^2}$,
  $p_0^2 = k_l^2 + k_0^2$, and $l_0^2 = k_t^2 + k_0^2$,
  \begin{align}
  A_{\mathrm{B}} &= \frac{l_0^2 q_0}{s_0^2 k_0} + \frac{p_0^2 s_0}{q_0^2 k_0}
    - 4\!\left(\frac{s_0}{k_0} + \frac{q_0}{k_0}\right)
    - \left(2 - \frac{k_t^2}{k_0^2}\right)\!\left[\left(\frac{k_t^2}{k_l^2} - 2\right)\frac{q_0}{k_0} - \frac{s_0}{k_0}\right], \\
  G_{\mathrm{B}} &= \left(\frac{k_t^2}{k_0^2} - 2\right)\!\left[\frac{s_0}{k_0} + \frac{q_0}{k_0}\left(\frac{k_t^2}{k_l^2} - 2\right)\right], \\
  B_{\mathrm{B}} &= 4\!\left(2 - \frac{k_t^2}{k_0^2}\right)
    - 4 q_0 s_0\!\left(\frac{1}{2 s_0^2} + \frac{1}{2 q_0^2} + \frac{1}{k_0^2}\right),
  \end{align}
  yielding $a_u = -A_{\mathrm{B}}/(2 B_{\mathrm{B}}) = +1.36345$ and
  $a_v = -G_{\mathrm{B}}/(2 B_{\mathrm{B}}) = -0.36697$ at $\nu=0.25$
  (whereas their Eq.~9.3.1 reproduces the exact \citet{Babich1962} formulas
  in \eqref{eq:D1D2-closed}--\eqref{eq:B0}).

  \item \textbf{\citet{Babich2004} (Eq.~10.20):}
  In terms of $a = v_p$, $b = v_s$, $c = c_R$, $l = 2/c^2 - 1/b^2$,
  $\zeta_1 = \sqrt{c^{-2} - a^{-2}}$, and $\zeta_2 = \sqrt{c^{-2} - b^{-2}}$,
  the printed transverse transport coefficient is
  \begin{equation}
  D = \mathrm{i}\,2 b^2 l\!\left[\zeta_1\!\left(\frac{1}{b^4} - \frac{1}{c^4}\right)
    + \frac{\zeta_2}{4}\!\left(\frac{1}{b^4} - \frac{4}{c^4}\right)\right],
  \end{equation}
  which maps to the transverse curvature sensitivity via
  $a_\beta = \operatorname{Im}(D)/\bigl[2(l/c^3)B_0\bigr]$ (with $B_0$ from
  \eqref{eq:app-D0}, reflecting the exact identity
  $D_{\mathrm{corrected}} = -\mathrm{i}(l/c^3)G_1$).
  Evaluated literally, this gives $a_\beta = +0.34239$ at $\nu=0.25$; changing
  the minus sign in $(\zeta_2/4)(1/b^4 - 4/c^4)$ to a plus sign restores the
  exact transverse coefficient $a_\beta = -0.13432124$.

  \item \textbf{\citet{Jin2005} (Eqs.~23--24):}
  With $c_l = v_p$, $c_t = v_s$, and $C' = 2(3 c_R^2 - 5 c_t^2)$,
  \begin{align}
  A' &= 2 c_l^2\sqrt{1 - \frac{c_R^2}{c_l^2}} - c_R^2\sqrt{1 - \frac{c_R^2}{c_t^2}}, \\
  B'_{\mathrm{printed}} &= -2 c_t^2\!\left(\frac{c_R^2}{c_l^2 - c_R^2}\sqrt{1 - \frac{c_R^2}{c_t^2}}
    + \frac{c_t^2}{c_t^2 - c_R^2}\sqrt{1 - \frac{c_R^2}{c_l^2}}\right),
  \end{align}
  with $a_\alpha = -A'/(2C') = +0.48217$ and
  $a_\beta = -B'_{\mathrm{printed}}/(2C') = -1.14292$ at $\nu=0.25$
  (compared with $B' = -1.80527\,c_R^2$ used in their Example~1, which gives
  $a_\beta = -0.15482$).

  \item \textbf{\citet{Zhang2020} (Eqs.~22--27):}
  With $c_l = v_p$, $c_s = v_s$, and denominator $C_{\mathrm{Z}} = 2(3 c_R^2 - 5 c_s^2)$
  (printed with symbol $G$ in their Eq.~25),
  \begin{align}
  A_{\mathrm{Z}} &= 2 c_l^2\sqrt{1 - \frac{c_R^2}{c_l^2}}
    - (c_s^2 - c_R^2)\sqrt{1 - \frac{c_R^2}{c_s^2}}
    + \frac{6 c_l^2 c_s^2}{c_l^2 - c_R^2}, \\
  B_{\mathrm{Z}} &= -\frac{c_s^2 c_R^2}{2(c_l^2 - c_R^2)}\sqrt{1 - \frac{c_R^2}{c_s^2}}
    - \frac{c_s^4}{c_s^2 - c_R^2}\sqrt{1 - \frac{c_R^2}{c_l^2}}
    + \frac{c_R^2 c_l^2}{c_l^2 - c_R^2},
  \end{align}
  giving $a_\alpha = -A_{\mathrm{Z}}/(2 C_{\mathrm{Z}}) = +1.35728$ and
  $a_\beta = -B_{\mathrm{Z}}/(2 C_{\mathrm{Z}}) = -0.44423$ at $\nu=0.25$
  (zero-crossing angle $\arctan\sqrt{-A_{\mathrm{Z}}/B_{\mathrm{Z}}} = 60.23^\circ$).
\end{itemize}
Table~\ref{tab:lit-defects} summarizes the exact
structural difference in each published treatment evaluated in
Table~\ref{tab:audit} and Fig.~\ref{fig:three-geom}a.

\begin{table}[!htbp]
\centering
\caption{Summary of structural differences among published homogeneous
Rayleigh-wave curvature formulations ($\nu=0.25$).}
\label{tab:lit-defects}
\resizebox{\linewidth}{!}{%
\begin{tabular}{lll}
\toprule
Reference & Exact algebraic origin of discrepancy & Effect on $(a_\alpha, a_\beta)$ \\
\midrule
\citet{Babich1962}, \citet{Gregory1971} & Full depth ODE with $m=g+p$ and $(\lambda+2\mu)\varepsilon_{\gamma\gamma}$ & Exact ($+1.9139,\;-0.1343$) \\
\citet{Biryukov1995} (Eq.~9.2.11) & Drops transverse curvature $p$ from depth ODE & $a_\alpha$ $-29\%$; $|a_\beta|$ $2.7\times$ high \\
\citet{Babich2004} (Eq.~10.20) & Printed sign typo $(\zeta_2/4)(1/b^4 - 4/c^4)$ for $(\zeta_2/4)(1/b^4 + 4/c^4)$ in $D$ & Exact once corrected ($+1.9139,\;-0.1343$); literal typo gives $+0.3424$ \\
\citet{Jin2005} (Eqs.~6--10, 23) & Uses $n=g-p$ in depth ODE + printed typo in $B'$ & $a_\alpha$ $4\times$ low; sphere sign reversed ($-0.661$) \\
\citet{Zhang2020} (Eqs.~7--8, 22--27) & Uses $n=g-p$ in depth ODE & $a_\alpha$ $-29\%$; $|a_\beta|$ $3.3\times$ high \\
\bottomrule
\end{tabular}}
\end{table}

\section{Principal Curvatures and Azimuth from Topographic Elevation}
\label{app:curv}

For a smooth topographic surface represented in Monge form $z = h(x,y)$ (with
$z$ positive upward), let $h_x, h_y$ and $h_{xx}, h_{xy}, h_{yy}$ denote the
first and second partial derivatives. The coefficients of the first and
second fundamental forms \citep{doCarmo1976} are
\begin{align}
E &= 1 + h_x^2, \qquad F = h_x h_y, \qquad G = 1 + h_y^2, \\
L &= \frac{-h_{xx}}{W}, \qquad M = \frac{-h_{xy}}{W}, \qquad N = \frac{-h_{yy}}{W},
\qquad W = \sqrt{1 + h_x^2 + h_y^2},
\end{align}
where the minus sign in $(L,M,N)$ enforces our convex-positive curvature
convention ($\kappa > 0$ on ridges and hilltops where $h_{xx}, h_{yy} < 0$,
and $\kappa < 0$ in valleys where $h_{xx}, h_{yy} > 0$). The Gaussian
curvature $K$ and mean curvature $H$ are
\begin{equation}\label{eq:app-KH}
K = \frac{LN - M^2}{EG - F^2},
\qquad
H = \frac{EN - 2FM + GL}{2(EG - F^2)},
\end{equation}
yielding the two principal curvatures
\begin{equation}\label{eq:app-k12}
\kappa_1 = H + \sqrt{\max(0, H^2 - K)},
\qquad
\kappa_2 = H - \sqrt{\max(0, H^2 - K)}.
\end{equation}
The principal direction $\phi$ corresponding to $\kappa_1$ is obtained from
the eigenvector $\mathbf{v}_1$ of the shape operator $\mathbf{I}^{-1}\mathbf{II}$
associated with $\kappa_1$. Because $\mathbf{v}_1$ is expressed in Monge
$(x,y)$ coordinate components, it must be normalized in the surface metric
$\mathbf{I}$ (i.e.\ $\mathbf{v}_1^T\mathbf{I}\mathbf{v}_1 = 1$), and the
relative azimuth $\psi = \theta - \phi$ entering the tangent-plane $2\psi$
apparent azimuthal anisotropy law \eqref{eq:2psi}--\eqref{eq:2psi-params}
must be evaluated via the metric inner product in the local orthonormal
tangent frame (rather than raw horizontal map-plane angles on steep slopes).

\bibliographystyle{elsarticle-num-names}
\bibliography{references}

\end{document}